\documentclass[aps,superscriptaddress,showpacs,amsmath,amssymb,nofootinbib]{revtex4-2}

\usepackage{orcidlink} 

\usepackage{graphicx} 
\usepackage{subfigure}
\usepackage{cancel}
\usepackage{comment}
\usepackage{xcolor}
\usepackage{amsmath,amssymb}
\usepackage{float}
\usepackage[margin=1in]{geometry}
\newcommand{\aW}{\alpha_{\scriptscriptstyle W}}

\newcommand{\mW}{m_{\scriptscriptstyle W}}
\newcommand{\sW}{s_{\scriptscriptstyle W}}
\def\nn{{\nonumber}}

\usepackage[mathlines]{lineno}
\usepackage{hyperref}   

\begin{document}

\title{Limits on Wino and Quintuplet Dark Matter with VERITAS Observations of Dwarf Spheroidal Galaxies}
\author{A.~Archer}
\affiliation{Department of Physics and Astronomy, DePauw University, Greencastle, IN 46135-0037, USA} 

\author{P.~Bangale\,\orcidlink{0000-0002-3886-3739}}
\affiliation{Department of Physics, Temple University, Philadelphia, PA 19122, USA} 

\author{M.~Baumgart\,\orcidlink{0000-0001-5205-3188}}
\affiliation{Department of Physics, Arizona State University, Tempe, AZ, 85287, USA}
\email{Matt.Baumgart@asu.edu}

\author{W.~Benbow\,\orcidlink{0000-0003-2098-170X}}
\affiliation{Center for Astrophysics $|$ Harvard \& Smithsonian, Cambridge, MA 02138, USA} 

\author{N.~R.~Bond\,\orcidlink{0009-0008-1656-4907}}
\affiliation{School of Physics, University College Dublin, Belfield, Dublin 4, Ireland} 

\author{J.~H.~Buckley\,\orcidlink{0000-0001-6391-9661}}
\affiliation{Department of Physics, Washington University, St. Louis, MO 63130, USA} 

\author{O.~Calcerano}
\affiliation{Department of Physics, Arizona State University, Tempe, AZ, 85287, USA}
\affiliation{Department of Physics, University of Washington, Seattle, WA, 98195, USA}
\email{calceoli@uw.edu}

\author{Y.~Chen\,\orcidlink{0009-0001-5719-936X}}
\affiliation{Department of Physics and Astronomy, University of California, Los Angeles, CA 90095, USA} 

\author{J.~L.~Christiansen\,\orcidlink{0000-0001-5811-9678}}
\affiliation{Physics Department, California Polytechnic State University, San Luis Obispo, CA 94307, USA} 

\author{A.~J.~Chromey}
\affiliation{Center for Astrophysics $|$ Harvard \& Smithsonian, Cambridge, MA 02138, USA} 

\author{A.~Duerr\,\orcidlink{0000-0003-1716-4119}}
\affiliation{Department of Physics and Astronomy, University of Utah, Salt Lake City, UT 84112, USA} 

\author{J.~Escudero~Pedrosa\,\orcidlink{0000-0002-4131-655X}}
\affiliation{Center for Astrophysics $|$ Harvard \& Smithsonian, Cambridge, MA 02138, USA} 

\author{S.~Feldman}
\affiliation{Department of Physics and Astronomy, University of California, Los Angeles, CA 90095, USA} 

\author{Q.~Feng\,\orcidlink{0000-0001-6674-4238}}
\affiliation{Department of Physics and Astronomy, University of Utah, Salt Lake City, UT 84112, USA} 

\author{L.~Fortson\,\orcidlink{0000-0002-1067-8558}}
\affiliation{School of Physics and Astronomy, University of Minnesota, Minneapolis, MN 55455, USA} 

\author{A.~Furniss\,\orcidlink{0000-0003-1614-1273}}
\affiliation{Santa Cruz Institute for Particle Physics and Department of Physics, University of California, Santa Cruz, CA 95064, USA} 

\author{W.~Hanlon\,\orcidlink{0000-0002-0109-4737}}
\affiliation{Center for Astrophysics $|$ Harvard \& Smithsonian, Cambridge, MA 02138, USA} 

\author{C.~E.~Hinrichs\,\orcidlink{0000-0001-6951-2299}}
\affiliation{Center for Astrophysics $|$ Harvard \& Smithsonian, Cambridge, MA 02138, USA and Department of Physics and Astronomy, Dartmouth College, 6127 Wilder Laboratory, Hanover, NH 03755 USA} 

\author{J.~Holder\,\orcidlink{0000-0002-6833-0474}}
\affiliation{Department of Physics and Astronomy and the Bartol Research Institute, University of Delaware, Newark, DE 19716, USA} 

\author{D.~Huang}
\affiliation{Department of Physics and Astronomy and the Bartol Research Institute, University of Delaware, Newark, DE 19716, USA} 

\author{M.~Iskakova}
\affiliation{Department of Physics, Washington University, St. Louis, MO 63130, USA} 

\author{W.~Jin\,\orcidlink{0000-0002-1089-1754}}
\affiliation{Department of Physics and Astronomy, University of California, Los Angeles, CA 90095, USA} 

\author{M.~Kertzman}
\affiliation{Department of Physics and Astronomy, DePauw University, Greencastle, IN 46135-0037, USA} 

\author{M.~Kherlakian}
\affiliation{Fakult\"at f\"ur Physik \& Astronomie, Ruhr-Universit\"at Bochum, D-44780 Bochum, Germany} 

\author{D.~Kieda\,\orcidlink{0000-0003-4785-0101}}
\affiliation{Department of Physics and Astronomy, University of Utah, Salt Lake City, UT 84112, USA} 

\author{T.~K.~Kleiner\,\orcidlink{0000-0002-4260-9186}}
\affiliation{DESY, Platanenallee 6, 15738 Zeuthen, Germany} 

\author{N.~Korzoun\,\orcidlink{0000-0002-4289-7106}}
\affiliation{Department of Physics and Astronomy and the Bartol Research Institute, University of Delaware, Newark, DE 19716, USA} 

\author{M.~Lundy\,\orcidlink{0000-0003-3802-1619}}
\affiliation{Columbia Astrophysics Laboratory, Columbia University, New York, NY 10027, USA} 

\author{G.~Maier\,\orcidlink{0000-0001-9868-4700}}
\affiliation{DESY, Platanenallee 6, 15738 Zeuthen, Germany} 

\author{M.~R.~Martin}
\affiliation{Department of Physics and Astronomy, University of Utah, Salt Lake City, UT 84112, USA} 

\author{C.~E.~McGrath\,\orcidlink{0000-0003-4427-6490}}
\affiliation{Department of Physics, Engineering Physics and Astronomy, Queen's University, Kingston, ON K7L 3N6, Canada}
\email{mcgrathconor94@gmail.com}

\author{P.~Moriarty\,\orcidlink{0000-0002-1499-2667}}
\affiliation{School of Natural Sciences, University of Galway, University Road, Galway, H91 TK33, Ireland} 

\author{R.~A.~Ong\,\orcidlink{0000-0002-4837-5253}}
\affiliation{Department of Physics and Astronomy, University of California, Los Angeles, CA 90095, USA} 

\author{A.~Pandey\,\orcidlink{0000-0003-3820-0887}}
\affiliation{Department of Physics and Astronomy, University of Utah, Salt Lake City, UT 84112, USA} 

\author{M.~Pohl\,\orcidlink{0000-0001-7861-1707}}
\affiliation{Institute of Physics and Astronomy, University of Potsdam, 14476 Potsdam-Golm, Germany and DESY, Platanenallee 6, 15738 Zeuthen, Germany} 

\author{E.~Pueschel\,\orcidlink{0000-0002-0529-1973}}
\affiliation{Fakult\"at f\"ur Physik \& Astronomie, Ruhr-Universit\"at Bochum, D-44780 Bochum, Germany} 

\author{J.~Quinn\,\orcidlink{0000-0002-4855-2694}}
\affiliation{School of Physics, University College Dublin, Belfield, Dublin 4, Ireland} 

\author{P.~L.~Rabinowitz\,\orcidlink{0000-0002-5104-5263}}
\affiliation{Department of Physics, Washington University, St. Louis, MO 63130, USA} 

\author{K.~Ragan\,\orcidlink{0000-0002-5351-3323}}
\affiliation{Physics Department, McGill University, Montreal, QC H3A 2T8, Canada} 

\author{P.~T.~Reynolds}
\affiliation{Department of Physical Sciences, Munster Technological University, Bishopstown, Cork, T12 P928, Ireland} 

\author{E.~Roache}
\affiliation{Center for Astrophysics $|$ Harvard \& Smithsonian, Cambridge, MA 02138, USA} 

\author{I.~Sadeh\,\orcidlink{0000-0003-1387-8915}}
\affiliation{DESY, Platanenallee 6, 15738 Zeuthen, Germany} 

\author{G.~H.~Sembroski}
\affiliation{Department of Physics and Astronomy, Purdue University, West Lafayette, IN 47907, USA} 

\author{D.~Tak\,\orcidlink{0000-0002-9852-2469}}
\affiliation{Department of Physics, Kyung Hee University, Seoul 02447, Republic of Korea}
\email{donggeun.tak@gmail.com}

\author{J.~V.~Tucci\,\orcidlink{0009-0001-7651-6762}}
\affiliation{Department of Physics, Indiana University Indianapolis, Indianapolis, Indiana 46202, USA} 

\author{V.~V.~Vassiliev}
\affiliation{Department of Physics and Astronomy, University of California, Los Angeles, CA 90095, USA} 

\author{D.~A.~Williams\,\orcidlink{0000-0003-2740-9714}}
\affiliation{Santa Cruz Institute for Particle Physics and Department of Physics, University of California, Santa Cruz, CA 95064, USA} 

\author{S.~L.~Wong\,\orcidlink{0000-0002-2730-2733}}
\affiliation{Physics Department, McGill University, Montreal, QC H3A 2T8, Canada} 

\author{T.~Yoshikoshi}
\affiliation{Institute for Cosmic Ray Research, University of Tokyo, 5-1-5, Kashiwa-no-ha, Kashiwa, Chiba 277-8582, Japan}

\collaboration{VERITAS Collaboration}

\begin{abstract}

We constrain two possible extensions of the Standard Model that provide weakly-interacting massive particle (WIMP) dark matter (DM) by means of a single electroweak multiplet.  One case is the SU(2)$_L$ triplet fermion, or wino; the other is an SU(2)$_L$ quintuplet.  We utilize their complete annihilation spectra to gamma rays, incorporating both line and continuum emission.  These contributions are determined via effective field theory calculations that perform resummation at the next-to-leading log (NLL) level. 
We use the dwarf spheroidal galaxy (dSph) dataset from the Very Energetic Radiation Imaging Telescope Array System (VERITAS) to probe these two promising scenarios. Firstly, we search for a significant gamma-ray excess in 638 hours of VERITAS observations of 17 dSph targets.  In the absence of any gamma-ray excess, we then proceed to place upper limits on the thermally averaged annihilation rate of each candidate DM particle.  Using recently calculated $J$-factors for our targets, limits at the thermal-relic masses of 2.9 TeV (13.6 TeV) for the wino (quintuplet) are $1.6\times10^{-25}$ cm$^3$/s ($3.9\times10^{-25}$ cm$^3$/s). This is comparable to other recent imaging atmospheric Cherenkov telescope (IACT) results, but incorporates a detailed prediction of the spectrum from dark matter annihilation from a wino or quintuplet dark matter particle. For WIMP masses above $\sim$10 TeV, the limits presented here are stronger.
\end{abstract}

\maketitle

\section{\label{sec:intro} Introduction} 
It has been over nine decades since Fritz Zwicky first proposed {\it dunkle Materie} to explain the evidence of missing mass in the Coma cluster \citep{Zwicky:1933gu}. 
All these years later, the true nature of dark matter (DM) still evades detection efforts.
We have, however, come up with a long list of viable particle candidates whose masses range over fifty orders of magnitude.
Among the many models contained in that range, the idea of DM as a relic population of ``heavy neutrinos'' remains simple and viable.  We thus focus this search on two leading candidates for such a weakly interacting massive particle (WIMP).   
This choice is motivated by the WIMP Miracle, which supposes that DM froze out of thermal equilibrium in the early Universe.  
Remarkably, the mass scale suggested to explain the current abundance from this simple cosmological history comes out to be $\mathcal{O}$(TeV), give or take a couple orders of magnitude, see  \citep{Ellis:1983ew,Dimopoulos:1990gf}.  For decades, particle physicists have taken this coincidence as a hint of a relationship between DM and the electroweak sector.  For a recent overview of the WIMP paradigm, see \cite{Feng_2023}.

A particularly simple implementation of this connection adds a new electroweak multiplet to the Standard Model.  
If the dark matter is only charged under SU(2)$_L$, then it must be in an odd-dimensional representation in order to be electrically neutral.  This also allows it to be a Majorana fermion.\footnote{One can extend this idea in many straightforward ways.  Giving the state nontrivial hypercharge allows the even-dimensional, or complex, representations of SU(2)$_L$ to have a neutral particle, as in the higgsino of supersymmetry.  Despite allowing a Majorana mass term, the DM multiplet could be a Dirac fermion.  It is also possible that DM is a scalar, is spin-1 \citep{Fujiwara:2025cuq}, or that the mass eigenstate is a superposition of different electroweak representations.  Placing limits on these scenarios would be straightforward, but are largely beyond our scope.  One may, however, trivially limit the scalar scenarios by doubling the predicted annihilation cross sections for the Majorana fermions \citep{Cirelli:2007xd}.  The Dirac-fermion case is trivially handled.  One doubles the Majorana cross section, since the Dirac fermion can be understood as two copies of the Majorana one, but then one divides the resulting flux by two to account for particle averaging and the requirement of particle-antiparticle annihilation, see \citep{Cirelli:2024ssz}.}
We prioritize fermion over scalar DM as the latter would suffer from a hierarchy problem similar to the Higgs boson.  
The smallest nontrivial real SU(2)$_L$ representation is the electroweak triplet, whose ``thermal-relic mass'' to constitute all the DM from thermal freeze-out is constrained at 2.9 TeV \citep{Bottaro:2021snn}. 
The state proposed as the superpartner of the $W$ boson, the wino, is itself a Marjorana triplet fermion.  In supersymmetry, it can naturally be the lightest sparticle in anomaly-mediation  \citep{Randall_1999}. 
However, while this top-down motivation is intriguing, a standalone new triplet state makes an excellent dark matter candidate whether or not it is part of a supersymmetric spectrum.  We will refer to it here as the ``wino.'' 

The second WIMP candidate we study is the electroweak quintuplet, which has a thermal-relic mass of 13.6 TeV \citep{Bottaro:2021snn}. 
The authors of \cite{Cirelli_2006} dubbed this ``Minimal Dark Matter.''  It is the unique SU(2)$_L$ multiplet that 1) is cosmologically stable, without invoking symmetries beyond the Standard Model gauge group, and that 2) keeps the Landau pole, where quantum effects cause the SU(2)$_L$ gauge coupling to diverge, beyond the Grand Unified Theory (GUT) scale $\sim$$ 10^{16}$ GeV.  Recent theoretical developments have also raised the stakes for the discovery of a quintuplet; its embedding in SO(10) \citep{Cho:2021yue} and SU(5) \citep{Toma:2024lmt} GUT models was finally achieved.  Additionally, a conjectured no-go theorem forbids the construction of a standalone quintuplet state in string theory \citep{Baumgart:2024ezp}.  Thus, its discovery could potentially overthrow a leading framework for quantum gravity.

As is the case with many phenomenological searches, the simple case of the thermal-relic scenario described above is contingent on the accuracy of our currently held assumptions about cosmological history. 
The implications for discovering these WIMPs at a mass other than their thermal-relic mass depend on whether the discovered value is lighter or heavier. 
If the former, the wino or quintuplet could constitute all the DM through a non-thermal-relic origin. 
Alternatively, it could have frozen out in the early Universe and now make up only a fraction of the DM.
For heavier masses, the relic abundance must be set by something other than thermal freeze-out, as the too-heavy DM would overclose the Universe ({\it cf.}~\cite{Fan:2013faa} for an overview of non-thermal-relic methods for producing wino DM).
A change to cosmological history, as in early matter domination ({\it cf.}~\cite{Allahverdi:2018aux}), can accommodate dark matter at heavier masses through other means.
As our current understanding of the early Universe has limitations, masses beyond those of the thermal-relic values may hold viable particles, and as such cannot be excluded.
Therefore, we leverage the broad
sensitive energy range of VERITAS to search over the much larger 800 GeV to 200 TeV mass range.

An important feature of these WIMP models is the self-annihilation of the DM into Standard Model particles through electroweak interactions. 
This introduces the possibility of detection for a variety of search techniques.  
Since states that interact solely in the  electroweak sector are difficult for the LHC to detect beyond $\sim$1 TeV \citep{Ostdiek:2015aga,Matsumoto:2017vfu,Baumgart:2024ezp}, and current direct detection limits are not sensitive enough to reach the predicted cross section \citep{Bottaro:2021snn,Chen:2023bwg}, we turn to indirect detection.  It is a feature of the WIMP paradigm that the same electroweak processes that set its relic abundance in the early Universe are still going on today and render dark matter visible by its annihilation products.
In particular, since VERITAS is a gamma-ray instrument, our goal is to search for DM by measuring photons produced directly from its annihilation.\footnote{It is also possible to do indirect detection via the {\it decay} products of metastable dark matter particles.  This signal can arise for a broad class of DM models (see \cite{Slatyer:2017sev}), but is beyond our scope here.  Unlike self-annihilating electroweak WIMPs, one typically needs a separate mechanism to set the relic abundance from the decay process that renders it observable.  Also, the photon flux from decaying DM scales like the dark matter density, $\rho_\text{DM}$, while that from annihilating particles goes like $\rho_\text{DM}^2$.  The latter better leverages VERITAS's design as a pointing telescope that can observe small regions of highly-concentrated dark matter, like dwarf galaxies and the Galactic Center.}  For much of our region of interest, this appears as a line feature.  However, we are additionally
sensitive to masses beyond the energy reach of VERITAS (85 GeV to $\gtrsim$30 TeV) through the softer, continuum spectrum of photons
 \citep{tak2022}. 
In addition to this work and past VERITAS publications \citep{Archambault_2017veritas, VTSDM2023, VTSDM2024}, it should be noted that the gamma-ray instruments MAGIC \citep{Acciari_2022magic, Abe_2023magic}, H.E.S.S. \citep{Abdallah_2015hess, Abdallah_2020hess, Abdallah_2022hess}, HAWC \citep{Albert_2018hawc, Albert_2020hawc}, and \textit{Fermi}-LAT \citep{Ackermann_2015flat, Ackermann_2015flat2, Albert_2017flat} also place limits based on the process of annihilation to photons.

The above indirect detection experiments use astrophysical reservoirs of DM, such as dwarf galaxies and the Milky Way, as their search targets. 
Although fainter and typically more distant than our Galactic Center (GC), the dwarf galaxies surrounding the Milky Way serve as excellent targets for indirect detection searches due to their abundance and dark matter-dominated nature. 
Of the many satellite galaxies, dwarf spheroidal galaxies (dSphs) have relatively well-understood DM distributions \citep{Evans_2016gs15, gs15, Ando2020}. These targets have the further advantage that the presumptive gamma-ray signal from dark matter annihilation has an angular extension that is for most objects smaller than the VERITAS field-of-view (3.5$^{\circ}$), simplifying the background estimation. While our GC remains a promising target for indirect detection, the estimates of the dark matter content of dSphs typically have much less systematic uncertainty ({\it cf.}~two-order-of-magnitude spread in exclusion limits in the GC limits of \cite{Acciari_2022magic} due to uncertainty in the Milky Way halo profile). Furthermore, there are no probable astrophysical sources of gamma-ray emission detected to date in dSph systems; they are considered ``background-free” dark matter search targets. Additionally, VERITAS has collected an extensive collection of observations on dSphs.  Thus, in this work, we search for annihilation of wino and quintuplet dark matter in dSphs.

We report upper limits for the wino and quintuplet DM models' thermally averaged annihilation rates.   
To obtain these limits, we utilize recent theoretical efforts that employ effective field theory (EFT) to include the leading-logarithm (LL) \citep{Baumgart:2017nsr} and next-to-leading logarithm (NLL) resummation for the photon spectra  \citep{Baumgart:2018yed,Baumgart:2023pwn}. We also apply the recently calculated set of DM densities for dSphs given in \cite{Ando2020}, which make use of physically motivated ``satellite priors'' to determine the mass distributions in dSphs. Using the archival data from VERITAS \citep{VTSDM2024}, we first search for an excess gamma-ray signal above the cosmic-ray background using standard VERITAS analysis methods. In the absence of a statistically significant gamma-ray signal, we perform a maximum likelihood analysis to search for signals consistent with the dark matter models, and proceed to place upper limits in the mass range from 800 GeV to 200 TeV.

The outline of this paper is as follows. 
In Section \ref{sec:DMSpec}, we introduce the theoretical frameworks that govern the nonrelativistic annihilation process of our DM particles and outline their implementation in obtaining a photon annihilation spectrum for each DM mass tested. 
We then, in Section \ref{sec:VTS}, give an overview of the technical details of the VERITAS instrument, the observations it makes, and how those observations are analyzed.
A full explanation of the analysis naturally follows in Section \ref{sec:analysis}.
We provide upper limits on the thermally averaged annihilation rate in Section \ref{sec:result}, and discuss and conclude in Section \ref{sec:discussion}. Lastly, in Appendix \ref{sec:appendix} we explore the uncertainties of our theoretical calculations and their effects.

\section{Dark Matter Spectra} \label{sec:DMSpec}
The annihilation of WIMPs at high energies produces a complicated final state that leads to a nontrivial spectrum of photons with energy $E_\gamma \lesssim M_\chi$, with $M_\chi$ the DM mass.  This qualitative property is not particularly surprising, as there are two-body processes, $\chi \chi \rightarrow \gamma \gamma$ and $\chi \chi \rightarrow \gamma Z$ that lead to nearly monochromatic photon lines at $M_\chi$.  Additionally, despite the perturbativity of the electroweak coupling, $\alpha_W$, multiple effects require all-orders resummation. WIMPs with $M_\chi \gtrsim$ 1 TeV experience the electroweak interaction as a long-range force.  This leads to the ``Sommerfeld enhancement'' of the annihilation cross section, as the wavefunction at the origin gets strongly deformed from that of a unit-magnitude plane wave, as elucidated in \cite{Hisano:2004ds}.  We compute Sommerfeld factors with the next-to-leading-order (NLO) electroweak potential given in \cite{Urban:2021cdu}.\footnote{The electroweak potential can also lead to dark matter bound states, or WIMPonium, which promptly decays.  However, this is a negligible effect for the triplet \citep{Asadi:2016ybp} and is generally subleading for the quintuplet \citep{Baumgart:2023pwn}.  We do not consider bound-state capture here, which is a conservative assumption for the limit we set, since it would only increase the WIMP annihilation rate.}  Another consequence of the $M_\chi \gg m_W$ regime (where $m_W$ is the $W$-boson mass) is the appearance of large radiative corrections, proportional to $\frac{\alpha_W}{\pi} \log^2(4M_\chi^2/m_W^2)$ and $\frac{\alpha_W}{\pi} \log(4M_\chi^2/m_W^2)$, where $\alpha_W$ is the Standard Model electroweak coupling.  We use the results of \cite{Baumgart:2017nsr}, \cite{Baumgart:2018yed} and \cite{Baumgart:2023pwn}, which employ a nonrelativistic effective field theory (NR-EFT) and soft-collinear effective theory (SCET) to resum the leading-log (LL) and next-to-leading-log (NLL) contributions to the differential semi-inclusive photon cross section.  These corrections supply the Sudakov factor that suppresses the production of exclusive two-body final states and also account for real-emission processes, like a $W^+ W^-\gamma $ final state.  WIMP annihilation in dSphs is a highly nonrelativistic process with initial particle velocities of $v/c\sim10^{-5}$.  Thus, in observing an energetic photon from the process, the recoil state points far away from the Earth.  Our observable of interest is therefore the semi-inclusive annihilation rate, $d\langle \sigma v \rangle_{\chi\chi\rightarrow \gamma +X}/dz$, where $X$ could be anything, {\it e.g.}~$\gamma, Z, W^+W^-$, etc., and $z$ is the fraction of the WIMP mass energy possessed by the observed photon, $z \equiv E_\gamma/M_\chi$.  In addition to the direct production of photons, the spectra for $z\lesssim0.5$ also receive important contributions from photons produced from the decay products of primary $W^\pm$ and $Z$.  We account for this radiation by employing the fragmentation functions implemented by \texttt{HDMSpectra} \citep{Bauer:2020jay}.\footnote{\cite{Baumgart:2017nsr} found that other Standard Model charged particles' production of photons did not lead to a significant modification of the photon spectrum.  This is thus a subleading contribution for $z$ well below the photon peak and it is conservative to neglect it since it would only contribute to an additional flux.}

One can find the full details of the calculation in \cite{Baumgart:2017nsr} and \cite{Baumgart:2018yed}, where in this work we use the full NLL-resummed result of the latter for the triplet.  For the quintuplet, we use the NLL-resummed result of \cite{Baumgart:2023pwn}.  Schematically, the differential cross section is given by 
\begin{align}
\frac{d\sigma}{dz} &= F \frac{d\hat{\sigma}}{dz} ,
\label{eq:dsig} 
\\[1em]
\left( \frac{d\hat{\sigma}}{dz} \right)^{\text{NLL}} & = H \cdot J_\gamma \cdot J_{\bar{n}} \cdot S \cdot \left[ H_{J_{\bar{n}}} \otimes H_S \otimes C_S \right]\,.
\label{eq:nllfact}
\end{align}
In these equations, $F$ is a combination of Sommerfeld factors where we have suppressed the SU(2)$_L$ indices of the $\chi^a$ fields participating in the annihilation.  We see in Eq.~\ref{eq:nllfact} the nontrivial factored form of $\frac{d\hat{\sigma}}{dz}$  into a hard function $H$ that captures the short-distance annihilation, a photon jet function $J_\gamma$, a recoiling jet function $J_{\bar n}$ characterizing the recoiling $X$ particles, and a soft function $S$ that quantifies wide-angle soft radiation.  The concentration of photons with $E_\gamma \lesssim M_\chi$ brings in further large logs in the form of $\log(1-z)$.  Resumming them properly requires a further refactoring to account for the hierarchy $M_\chi \gg (1-z) M_\chi \gg m_W$.  This leads to the functions appearing as convolutions marked with $\otimes$, the hard-jet function, $H_{J_{\bar{n}}}$, the hard-soft function $H_S$, and the collinear-soft function $C_S$.  We have suppressed the dependence on physical and renormalization scales in these quantities.  Appendix \ref{sec:appendix} provides a quantification of the theoretical uncertainty of the result due to the presence of renormalization scales.  We also list there our numerical inputs.  A benefit of the EFT approach is that the nontrivial functions in Eq.~\ref{eq:nllfact} with either ``$J$'' or ``$S$'' in their names are universal for odd-dimensional SU(2)$_L$ representations.  Thus, we can use the same expressions for both the wino/triplet and the quintuplet. Sommerfeld factors do require a separate determination for each representation, but this is a straightforward exercise in solving the Schr\"odinger equation numerically.

To convert the differential cross section in Eqs.~\ref{eq:dsig} and \ref{eq:nllfact} to a more directly observable quantity, we adopt the approach of \cite{Rinchiuso:2018ajn}.  Firstly, we separate the two-body processes that involve a final-state photon, which has $E_\gamma = M_\chi$; these are the ``line'' contributions to the observable.  Processes involving 3-body or higher-multiplicity final states, such as $W^+W^-\gamma$, which are nonetheless computed from first principles in our EFT, give the so-called ``endpoint'' contributions.
\begin{equation}
\left( \frac{d\sigma}{dE} \right)^{\text{NLL}} = \sigma_{\text{line}} \left[ 2 \delta(E-M_\chi) + \frac{dN_\gamma(E)}{dE}^{\text{endpoint}} \right],
\label{eq:nllalt}
\end{equation}
where we have switched the differential variable to $E (= z \, M_\chi)$.  The factor of 2 multiplying the $\delta$-function accounts for the possibility of observing either photon in the line $\chi\chi \rightarrow \gamma \gamma$ process. At LL, the expression for the overall factor is relatively simple.  
\begin{equation}
\sigma^{\text{LL}}_{\text{line}} = \frac{2 |s_{0\pm}|^2 \pi \alpha_W^2 \sin^2\theta_W}{M_\chi^2 \, v} \, e^{-\frac{4 \alpha_W}{\pi}\log\left( \frac{2M_\chi}{m_W} \right)^2},
\end{equation}
where $s_{0\pm}$ is the Sommerfeld factor that gives the contribution of the $\chi^+\chi^-$ state to the wavefunction at the origin, and $v$ is the relative velocity.  We stress, though, that this analysis uses the more complete (and complicated) $\sigma^{\text{NLL}}_{\text{line}}$ given in \cite{Baumgart:2018yed}.  Having the differential annihilation rate with the velocity-averaged $\langle \sigma v \rangle_{\text{line}}$ factored out gives the differential flux
\begin{equation}    
\frac{d\phi_\gamma^{\text{DM}}}{dE}(\Delta\Omega, E) = \frac{\langle \sigma v \rangle_{\text{line}} \, J(\Delta \Omega)}{8\pi M_\chi^2} \left[ \frac{dN_\gamma(E)}{dE} \right],
\label{eq:dflux}
\end{equation}
where $\Delta \Omega$ is the solid angle of our observation region and $J(\Delta \Omega)$ is the ``$J$-factor'' that quantifies the dark matter density of our target.  We define the ``spectral shape'' as 
\begin{equation}\label{eq:photonSpectrum}
\left[\frac{dN_{\gamma}(E)}{dE}\right]
=
\begin{cases}
2\,\delta\bigl(E - M_{\chi}\bigr) 
& (i) \\[1em]
+\;\displaystyle\left(\frac{dN_{\gamma}(E)}{dE}\right)^{\mathrm{endpoint}} 
& (ii) \\[1em]
+\;\displaystyle\left(\frac{dN_{\gamma}(E)}{dE}\right)^{\mathrm{continuum}} 
& (iii)
\end{cases}
\end{equation}
The terms $(i)$ and $(ii)$ are just those in the brackets of Eq.~\ref{eq:nllalt}, and are obtained from first principles EFT calculations. 
We calculate term $(iii)$ from \texttt{HDMSpectra} \citep{Bauer:2020jay} to account for photons produced from $W^\pm$ and $Z$ decay products, as described above. In particular, 
\begin{equation}
\left(\frac{dN_{\gamma}(E)}{dE}\right)^{\mathrm{continuum}} = \frac{2}{\sigma_{\text{line}}} \left(\sigma^{\text{LL}}_{Z+X} F_{Z \rightarrow \gamma} + \sigma^{\text{LL}}_{W+X} F_{W \rightarrow \gamma}\right),
\label{eq:cont}
\end{equation}
where we multiply the fragmentation functions, $F$, which quantify the rate to produce photons from each mother particle, by the fully semi-inclusive cross sections to get either a $Z$ or $W$ boson computed at LL.\footnote{Since the $F_{Z/W \rightarrow \gamma}$ fragmentation functions are only implemented in HDMSpectra at the LL level, employing NLL cross sections for the $Z/W$ production in the continuum would not bring the full continuum contribution up to NLL accuracy.  However, the cross section to get a photon from a $W$ or $Z$ decay is suppressed relative to the others, $\mathcal{O}(\alpha_W^4)$ at lowest order for continuum photons, compared to $\mathcal{O}(\alpha_W^2)$ for the line and $\mathcal{O}(\alpha_W^3)$ for the endpoint.  Furthermore, as we see in Fig.~\ref{fig:predicted_flx}, the flux from continuum photons only dominates for $E_\gamma \lesssim 0.5 M_\chi$, making it irrelevant for the detailed lineshape at $E_\gamma \approx M_\chi$.  Thus, while having the continuum photon spectrum at NLL is a worthwhile future direction, it is nonetheless a correction on top of an already suppressed effect, and one of minimal relevance to the thermal-relic cases of greatest interest (see Fig.~\ref{fig:decomp}).}  The factor of 2 accounts for the fact that fragmentation functions are normalized ``per particle'' and the semi-inclusive cross sections produce two $Z$s or $W$s in their leading terms, and contributions other than exclusive $ZZ$ or $W^+W^-$ are multiplied by $1/2$ by construction.  Lastly, the fragmentation functions are run down from a high-scale of 1 TeV.  This is to avoid double-counting with the endpoint photons computed in the EFT.

Although the flux in Eq.~\ref{eq:dflux} contains a $\delta$-function, convolving it with the energy resolution of VERITAS will return a numerical quantity.  We calculate $\frac{dN_{\gamma}(E)}{dE}$ in Eq.~\ref{eq:photonSpectrum} for a given mass point and representation, and then test what limit this puts on the combined overall factor $\langle \sigma v \rangle_{\text{line}} \, J(\Delta \Omega)$.\footnote{The numerical Standard Model parameters we used, along with the electroweak multiplet mass splitting, are given at the end of Appendix \ref{sec:appendix}.}  Since we have $J(\Delta \Omega)$ quantified, up to systematic uncertainty, in the analysis below, we phrase this as a limit on $\langle \sigma v \rangle_{\text{line}}$ only.  In terms of exclusive cross sections, $\langle \sigma v \rangle_{\text{line}} = \langle \sigma v \rangle_{\chi\chi\rightarrow \gamma \gamma} + \frac 1 2 \langle \sigma v \rangle_{\chi\chi\rightarrow \gamma Z} $. If the limit on $\langle \sigma v \rangle_{\text{line}}$ is below the prediction for this quantity for a wino/triplet or quintuplet added to the Standard Model at a given value of $M_\chi$, we can thus consider it ruled out as a full explanation of DM.

\section{VERITAS Instrument and Observations} \label{sec:VTS}
\subsection{The VERITAS Instrument}
VERITAS, located at the Fred Lawrence Whipple Observatory in southern Arizona, USA, is an array of four imaging atmospheric Cherenkov telescopes (IACTs) for gamma-ray astronomy in the TeV regime. VERITAS detects the fast (ns) pulses of Cherenkov radiation induced by extensive air showers (EAS), which form when gamma rays interact in the upper atmosphere. Imaging the Cherenkov light pool stereoscopically enables the reconstruction of the direction and energy of the primary gamma ray. The faint nature of the Cherenkov flashes and the location of their occurrence means that VERITAS can only take data on dark nights with clear weather.  Hadronic cosmic rays produce similar EAS that constitute a large background. Discrimination between gamma-ray and background hadronic  events is achieved through Cherenkov imaging of the EAS and applying offline image analysis techniques, such as selecting on differences between the shapes of gamma-like and hadronic-like images on the cameras. 

Each VERITAS telescope \citep{Holder2006} has a 12~m diameter reflector, comprised of 350 hexagonal mirrors mounted on a Davies-Cotton optical support structure. Located in each telescope's focal plane is a 499 photomultiplier-tube  camera with a total field-of-view (FOV) of 3.5$^\circ$. VERITAS can detect
gamma rays in the energy range 85 GeV to $\gtrsim$30 TeV, but the energy threshold for spectral reconstruction is $>100$~GeV.  The response of VERITAS is strongly energy-dependent, with an optimal energy resolution of 17\% and angular resolution (68\% containment radius) of 0.08$^\circ$ occurring at 1~TeV. The peak effective collecting area of VERITAS is $\sim10^5$~m$^2$ with a resulting sensitivity that allows for a 5$\sigma$ detection above background of a source with flux of 1$\%$ of the Crab Nebula in $<$25 hours of observation.

\subsection{VERITAS Observations}\label{Obs}
Between 2007 and 2018 VERITAS conducted an extensive survey of dSphs to search for evidence of DM via its annihilation to final states with photons. The survey included deep exposures (100+ hrs) on the targets with the largest inferred DM densities, and  less deep exposures on several other dSphs. In total, the quality selected data set consists of 638 hours of observations for 17 dSph targets, with the largest exposure being that of Ursa Major II ($\sim$212 hours). The targets are listed in Table \ref{tab:VTSRes}.

All observations were conducted in ``wobble'' mode \citep{wobbleObs}, whereby 
the target was offset by 0.5$^\circ$ from the center of the FOV, to allow the cosmic-ray background to be simultaneously estimated. The VERITAS dSph observations were conducted as a set of ``runs,'' with each run typically 20 - 30 minutes in duration, with the run wobble offset direction alternated sequentially in each of the four cardinal directions to minimize systematic effects due to zenith-angle differences. 

\subsection{VERITAS Analysis}
Analysis of the VERITAS data, including  calibration and event reconstruction, was performed using two independent software packages \citep{Eventdisplay, VEGAS}. In this analysis, moderate selection requirements (cuts), optimized for the energy range in which VERITAS is most sensitive, were used for gamma-ray selection / hadron rejection. The resulting energy thresholds for the analysis are typically in the range 200 GeV to 300 GeV for the individual observing runs, depending on the zenith angle of the run.   

A reflected-region background estimation method \citep{Berge_2007} was used to search for a potential excess of candidate gamma-ray events from the direction of each dSph target; each ON-source region was defined as a circular region around the target position while multiple identically sized OFF regions are then positioned in a ring at equal distances from the center of the FOV as the ON region (determined by the wobble offset) to estimate the background. The significances of the excess gamma-ray counts above background were then estimated using Equation 17 of \cite{LiMa1983}. 

The angular size of the ON region chosen for the analysis of each object varied depending on the target exposure time. This size was selected to maximize the amount of the dSph's dark matter content contained in the ON region while minimizing systematic uncertainties (for more details, see \cite{VTSDM2024}). 
No significant gamma-ray excess was detected from any of the dSph targets. 
The list of targets, exposure times, angular sizes used for the reflected region analyses, and the gamma-ray excess significances above background of the VERITAS dSph dataset can be seen in Table \ref{tab:VTSRes}.
More detailed information, such as ON and OFF counts for each target, can be found in \cite{VTSDM2024}.

\begin{table}[t!]
	\centering 
	\begin{tabular}{c | r | c | r  }
    \hline\hline
    Target name &  Exposure & $\theta_{\rm cut}$ & Significance \\ 
    & [hours] & [deg] & [$\sigma$] \\ \hline
    Bo\"otes  &    13.98  &  0.141  &  0.8  \\ 
    Coma Berenices  &   39.76  &  0.110  &  -0.2   \\ 
    CVn I  &   9.72  &  0.141  &  0.3  \\ 
    CVn II  &    8.14  &  0.141  &  1.6   \\ 
    Draco II  &  8.02  &  0.141  &  0.0  \\ 
    Hercules I  &  9.46  &  0.141  &  0.2    \\ 
    Leo I  &  5.66  &  0.141  &  -0.1   \\ 
    Leo II  &  11.31  &  0.141  &  0.2   \\ 
    Leo IV  &   0.48  &  0.141  &  -1.2   \\ 
    Leo V  &   1.38  &  0.141  &  -0.5   \\ 
    Segue 1  &   126.29  &  0.110  &  0.2   \\ 
    Segue 2  &  12.51  &  0.110  &  -0.5   \\ 
    Sextans I  &   7.45  &  0.141  &  0.2  \\ 
    Triangulum II  &   29.51  &  0.110  &  -2.0    \\ 
    Ursa Major I  &    6.63  &  0.141  &  0.6   \\ 
    Ursa Major II  &   212.32  &  0.089  &  -0.8   \\ 
    Ursa Minor  &  135.3 & 0.110  &  -0.3 \\ 
    \hline\hline
    \end{tabular}
    \caption{VERITAS dSph analysis: name, exposure time, the angle defining the ON region's size ($\theta_{\rm cut}$)} and  excess significance for each target.
    \label{tab:VTSRes}
\end{table}

\section{Dark Matter Analysis} \label{sec:analysis}

\subsection{Predicted Gamma-Ray Flux}\label{sec:signal}

The gamma-ray flux from DM self-annihilation, $\phi_\gamma^{\text{DM}}$, is composed of two terms: the so-called ``particle physics factor" which defines the products of gamma-ray annihilation and is based on theoretical models, and the astrophysical ``$J$-factor" which characterizes the target's DM density and is determined through observations and modeling. We define $\phi_\gamma^{\text{DM}}$ for an observation region with solid angle $\Delta \Omega$ as: 
\begin{equation}
    \phi_\gamma^{\text{DM}} ( \Delta \Omega ) = \frac{1}{8\pi}\frac{\langle\sigma v \rangle_{\rm line}}{M_\chi^2}\int_{E_\text{min}}^{E_\text{max}}\frac{dN_\gamma\left(E\right)}{dE}dE\times\int_{ \Delta \Omega}\frac{dJ}{d\Omega}d\Omega
\end{equation}
where $\langle\sigma v \rangle_{\rm line}$ is defined  by velocity-averaging the product of $\sigma_{\rm line} v$, where $\sigma_{\rm line}$ is defined in Section \ref{sec:DMSpec}.\footnote{The physics of Sommerfeld factors allows us to greatly simplify the process of velocity-averaging.  The only explicit dependence of the annihilation rate on velocity comes in the computation of Sommerfeld factors.  Sommerfeld enhancement saturates once the velocity $v \lesssim m_W/M_\chi$ \citep{Hisano:2004ds}. Taking $v = 2 \times 10^{-5}$ (natural units) as a typical DM velocity in a dwarf galaxy \citep{Martinez:2010xn,McGaugh:2021tyj}, we see that this is more than an order of magnitude smaller than $m_W/M_\chi$ even for the maximum $M_\chi$ we tested, 200 TeV.  Thus, for our range of interest, we are well within the saturation point, as was borne out by computing Sommerfeld factors for velocities within a factor-of-a-few of $2 \times 10^{-5}$.}  \enlargethispage{\baselineskip} The DM mass is given by $M_\chi$ and $\frac{dN}{dE}$ is photon spectrum given in  Eq.~\ref{eq:photonSpectrum}. Together these make up the ``particle physics factor."

The term $\frac{dJ}{d\Omega}$ is the differential $J$-factor, which is found by performing a line-of-sight integral on the squared DM density profile: 
\begin{equation}
    \frac{dJ}{d\Omega} = \int_\text{los} \rho^2(l,\Omega)dl\,.
\end{equation}
For the purposes of this analysis, the Navarro-Frenk-White (NFW) model is used to predict the DM density:
\begin{equation}
    \rho(r)=\frac{\rho_s}{(r/r_s)(1+(r/r_s))^2},
\end{equation}
where $r_s$ and $\rho_s$ are a scale radius and density, respectively. The above holds true for all values of $r<r_t$, after which $\rho=0$. The truncation radius $r_t$ marks the outer boundary of the DM halo. In this work we make use of the Ando+20 \citep{Ando2020} estimations of the NFW parameters ($\rho_s$, $r_s$, and $r_t$) to calculate the $J$-factors (more specifics surrounding the parameters used is presented in Ref. \cite{VTSDM2024}). Table \ref{tab:j_pars} shows the values of the integrated $J$-factors at both 0.5$^\circ$ and at the angle used to define the ON region.  Uncertainties in the $J$-factor arise mainly from sensitivity to priors, for which Ando+20 uses a physically motivated ``satellite'' set, determined from semi-analytic halo models.  There are additional systematic uncertainties on the observational inputs to their analysis, such as the line-of-sight velocity dispersion $\sigma_{\rm los}$, and half-light radius $\theta_h$, especially for the ultrafaint dSphs where data are sparse.

\begin{table}[t!]
	\centering 
	\begin{tabular}{c | c c}
    \hline\hline
    Dwarf & log$_{10}J(\theta_{\rm cut})$ & log$_{10}J(0.5^{\rm o})$ \\ 
    &[GeV$^2$/cm$^5$] & [GeV$^2$/cm$^5$] \\ \hline
    Bo\"otes  & $17.67_{-0.25}^{+0.26}$ & $17.77_{-0.24}^{+0.23}$  \\ 
    Coma Berenices & $18.16_{-0.32}^{+0.29}$& $18.37_{-0.33}^{+0.30}$  \\ 
    CVn I   &  $17.31_{-0.12}^{+0.15}$& $17.38_{-0.11}^{+0.11}$  \\ 
    CVn II  &  $17.16_{-0.44}^{+0.38}$&$17.19_{-0.47}^{+0.37}$  \\ 
    Draco II  &  $19.14_{-0.25}^{+0.25}$&$19.49_{-0.25}^{+0.20}$  \\ 
    Hercules I  & $16.92_{-0.36}^{+0.31}$&$16.93_{-0.39}^{+0.34}$  \\ 
    Leo I  &  $17.63_{-0.08}^{+0.09}$&$17.70_{-0.08}^{+0.07}$  \\ 
    Leo II  & $17.48_{-0.09}^{+0.09}$&$17.54_{-0.10}^{+0.10}$  \\ 
    Leo IV  & $16.57_{-0.64}^{+0.52}$&$16.56_{-0.66}^{+0.57}$  \\ 
    Leo V  &   $16.57_{-0.69}^{+0.60}$&$16.58_{-0.69}^{+0.60}$  \\ 
    Segue 1  & $18.61_{-0.41}^{+0.34}$&$18.91_{-0.48}^{+0.39}$  \\ 
    Segue 2  & $17.15_{-0.79}^{+0.48}$&$17.23_{-0.99}^{+0.58}$  \\ 
    Sextans I  & $17.87_{-0.28}^{+0.28}$&$18.05_{-0.29}^{+0.25}$  \\ 
    Triangulum II  & $17.56_{-0.77}^{+0.60}$&$17.65_{-0.90}^{+0.68}$  \\ 
    Ursa Major I  & $18.05_{-0.24}^{+0.21}$&$18.19_{-0.25}^{+0.22}$  \\ 
    Ursa Major II  & $18.43_{-0.38}^{+0.35}$&$18.79_{-0.48}^{+0.36}$  \\ 
    Ursa Minor  & $18.22_{-0.24}^{+0.25}$&$18.47_{-0.22}^{+0.20}$ \\
    \hline\hline
    \end{tabular}
    \caption{The integrated $J$-factors obtained from \citep{Ando2020} for each dSph used in this analysis at both the angle used to define the ON region and at 0.5$^\circ$.} 
    \label{tab:j_pars}
\end{table}

\subsection{Predicted DM Signal}
\begin{figure*}[t!]
    \centering
    \subfigure{\includegraphics[width=0.49\linewidth]{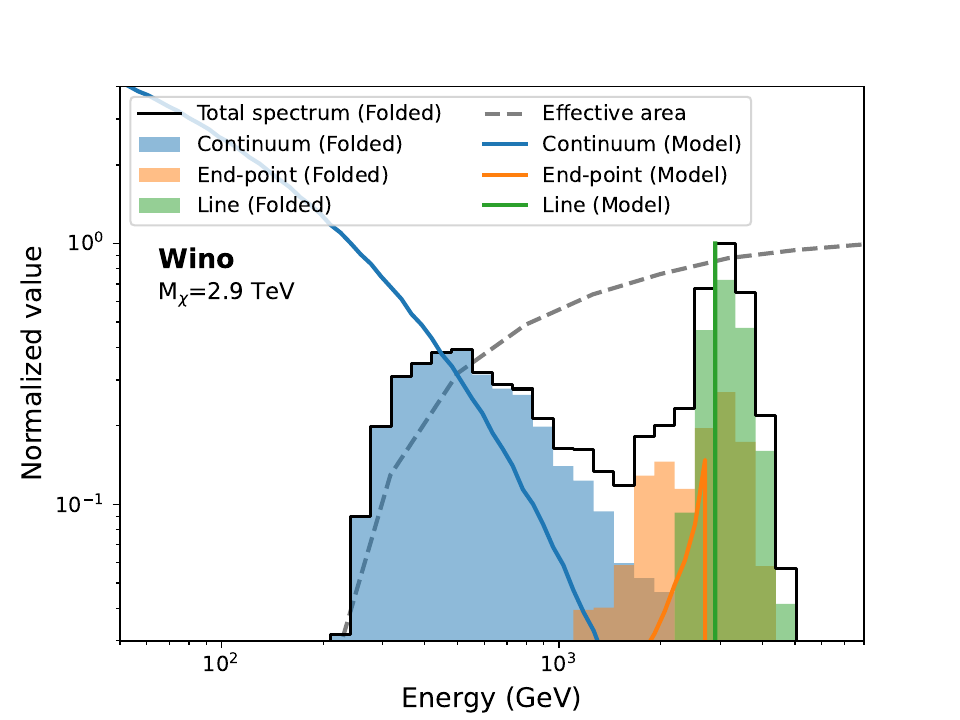}}
    \subfigure{\includegraphics[width=0.49\textwidth]{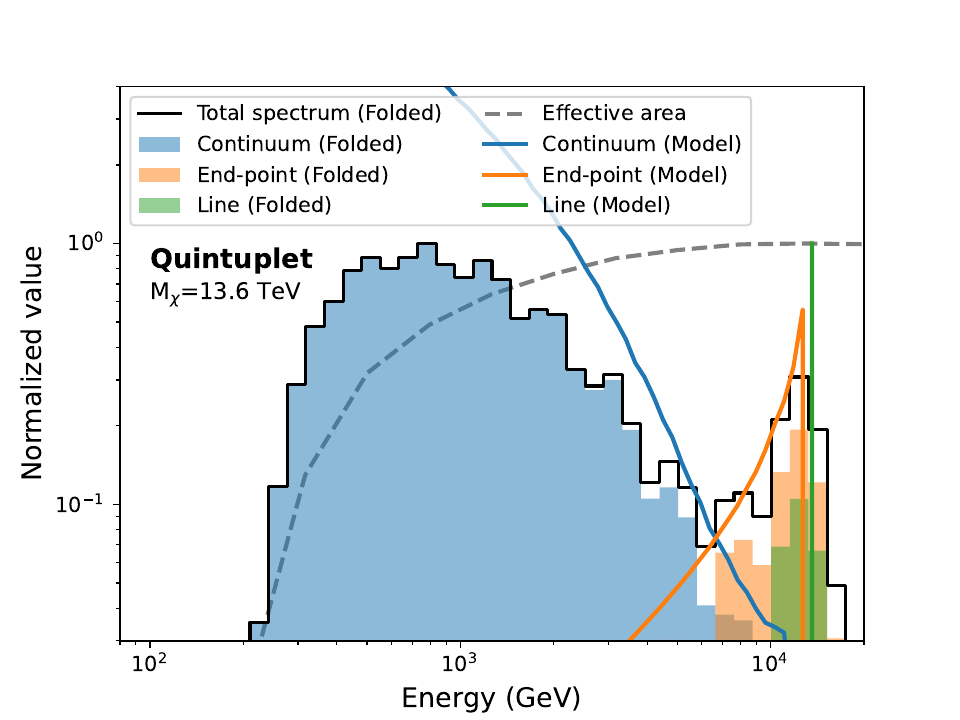}}\\
    \subfigure{\includegraphics[width=0.49\textwidth]{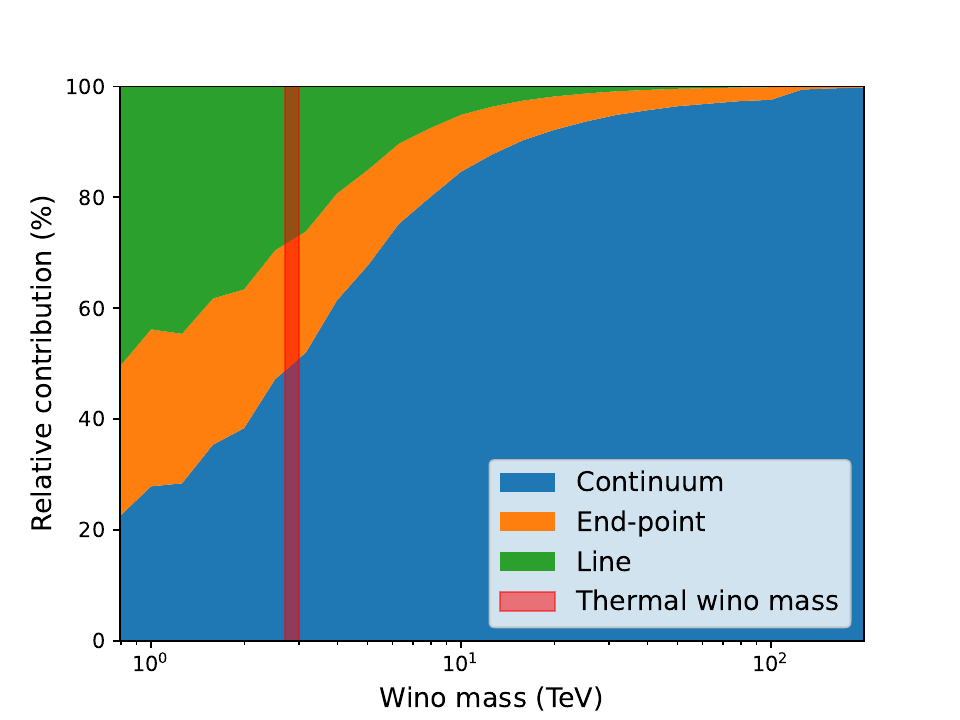}}
    \subfigure{\includegraphics[width=0.49\textwidth]{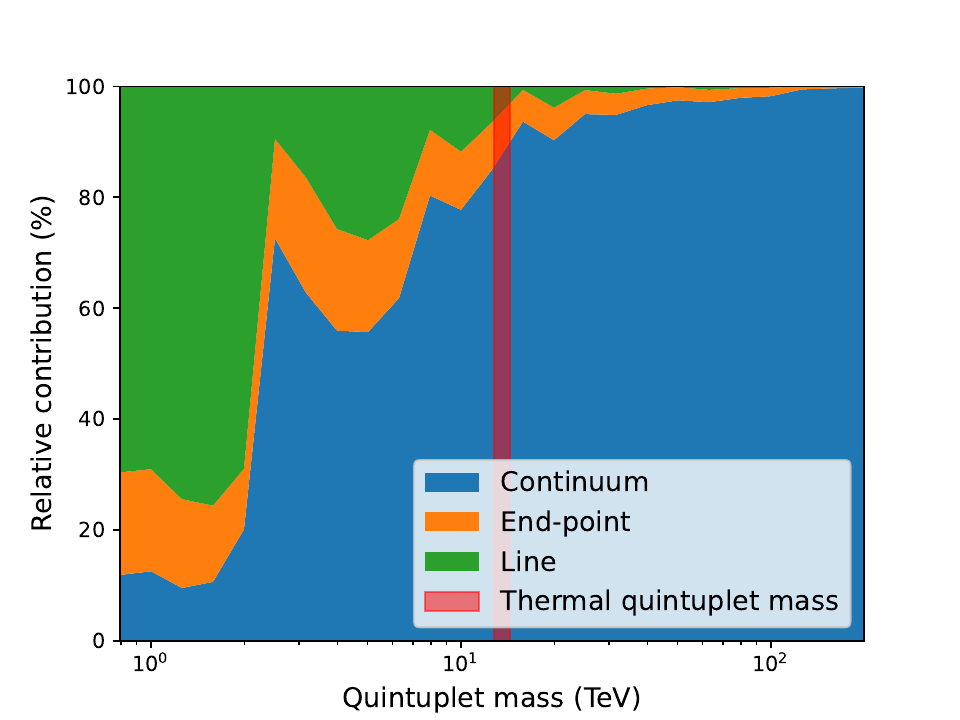}}
    \caption{Decomposed gamma-ray spectra and the relative contributions from wino (left) and quintuplet (right) DM annihilation channels. The top panels present the decomposed spectra originating from the annihilation of thermal-relic-mass DM particles. The blue, orange, and green solid lines represent the theoretical predictions based on Equation~\ref{eq:photonSpectrum}, while the shaded histograms correspond to the spectra convolved with the VERITAS instrument response functions (Equation~\ref{eq:GammSignal}). The black histogram denotes the total predicted spectrum. For reference, the gray dashed line indicates the VERITAS effective area. The folded spectrum and effective area are normalized to their respective maximum values, while the theoretical model is normalized to the value of its line component. The bottom panels display the relative contributions of each component to the total predicted counts: blue for the continuum, orange for the endpoint, and green for the line emission. This is given as a function of DM mass for the two candidate particles. The vertical red-shaded band marks the thermal-relic DM mass.}
    \label{fig:predicted_flx}
\end{figure*}

The number of expected gamma-ray events is given by: 
\begin{equation}\label{eq:GammSignal}
    g = \frac{\langle\sigma v \rangle_{\rm line} \,T_{obs}}{8\pi M^2_\chi} \int_0^\infty\int_0^\infty\frac{dN_\gamma\left(E'\right)}{dE'}J(E')A(E')D(E|E')dE'dE
\end{equation}
where $T_{obs}$ is the observation time, $A(E')$ is the VERITAS effective collection area, $D(E|E')$ is the energy migration matrix, and $J(E')$ is the $J$-Factor after being convolved with the VERITAS energy-dependent point spread function.  
The photon spectrum $dN/dE'$ is given in Eq.~\ref{eq:photonSpectrum}. In Eq.~\ref{eq:GammSignal}, $E^\prime$ is the true energy while $E$ is the observed energy.  

Figure~\ref{fig:predicted_flx} shows the decomposed predicted gamma-ray spectra from DM annihilation for wino (left) and quintuplet (right) candidates. The top panels present both the theoretical spectra (solid lines; Equation~\ref{eq:photonSpectrum}) and the predictions after convolving with the VERITAS instrument response functions (shaded histograms; Equation~\ref{eq:GammSignal}) for the continuum (blue), end-point (orange), and line (green) components. The total folded spectrum is shown in black, and the VERITAS effective area is overlaid as a gray dashed curve. Due to the finite energy resolution of VERITAS, the folded spectra appear broader than their theoretical counterparts. Additionally, the signal below 300 GeV is suppressed by the energy dependence of the VERITAS collecting area near the threshold. In the wino case, the line component dominates, whereas for the quintuplet, the continuum contribution is more prominent. The bottom panels display the relative contributions of each component to the predicted gamma-ray counts as functions of DM mass. These results indicate how the dominant emission component changes with mass. Generally, the line spectrum is significant at low masses, while the continuum dominates in the higher-mass regime. The contribution from the end-point component remains relatively stable. 

\subsection{Maximum Likelihood Estimation}
\label{subsec:mle}

In order to place upper limits (ULs) on the thermally averaged annihilation rate, a maximum likelihood estimation (MLE) as described in \cite{Aleksi__2014} is used. We define our likelihood function as:
\begin{equation}
    \mathcal{L}=\frac{(g+\alpha\, b)^{N_\text{on}}e^{-(g+\alpha\, b)}}{N_\text{on}!}\frac{b^{N_\text{off}}e^{-b}}{N_\text{off}!}\prod^{N_\text{on}}_{i=1}P_{i}(E_i|M_{\chi},\langle \sigma v \rangle)
\end{equation}
where $\alpha$ is a background normalization factor defined by the ratio of OFF regions to the ON region, $b$ is the expected number of background counts from the OFF regions, $g$ is the predicted gamma-ray signal from DM annihilation as defined in Equation \ref{eq:GammSignal}, and $P_{i}(E_i|M_{\chi},\langle \sigma v \rangle)$ is the predicted distribution of counts in the ON region given by:
\begin{equation}
    P_{i}(E_i|M_{\chi},\langle \sigma v \rangle) = \frac{g\, p_{\rm on}(E_i)+\alpha \, b\, p_{\rm off}(E_i)}{\alpha\, b + g}
\end{equation}
where $p_{\rm on/off}$ are the probability density functions for signal and background, respectively. To place ULs on the annihilation rate, we then maximize the log of the likelihood function with respect to $\langle \sigma v \rangle$ and $b$: 
\begin{equation}
    \log\mathcal{L} = N_{\rm off} \log b - g - (1+\alpha)b+\sum^{N_{on}}_{i=1}\log(\alpha\, b\, p_{{\rm off},i}+g\, p_{{\rm on},i})\,.
\end{equation}
The sensitivity of the analysis can be improved by the use of a joint likelihood analysis which combines the likelihood functions of multiple dSphs:
\begin{equation}
    \mathcal{L}_{\rm comb.} = \prod^{N_{\rm dSph}}_{i=1} \mathcal{L}_i\,.
\end{equation}
Finally the significance of the DM signal against the background can be measured by comparing the likelihood of the null hypothesis, $\mathcal{L}_{S=0}$ to the alternative hypothesis $\mathcal{L}_{S\neq 0}$:
\begin{equation}
    \lambda=-2\log\left(\frac{\mathcal{L}_{S=0}}{\mathcal{L}_{S\neq0}}\right  )\,.
\end{equation}

When the significance falls below the threshold ($\lambda \leq 10$, or an approximate detection significance of 3$\sigma$), we derive one-sided 95\% confidence-level ULs on the thermally averaged annihilation rate for the wino and quintuplet models. The 95\% confidence-level UL is defined as the value of the annihilation rate at which $\lambda = 2.71$. Further discussion of the analysis method employed is presented in a previous VERITAS publication \citep{VTSDM2024}.

\section{Results} \label{sec:result}
\begin{figure*}[t!]
    \centering
    \includegraphics[width=0.49\textwidth]{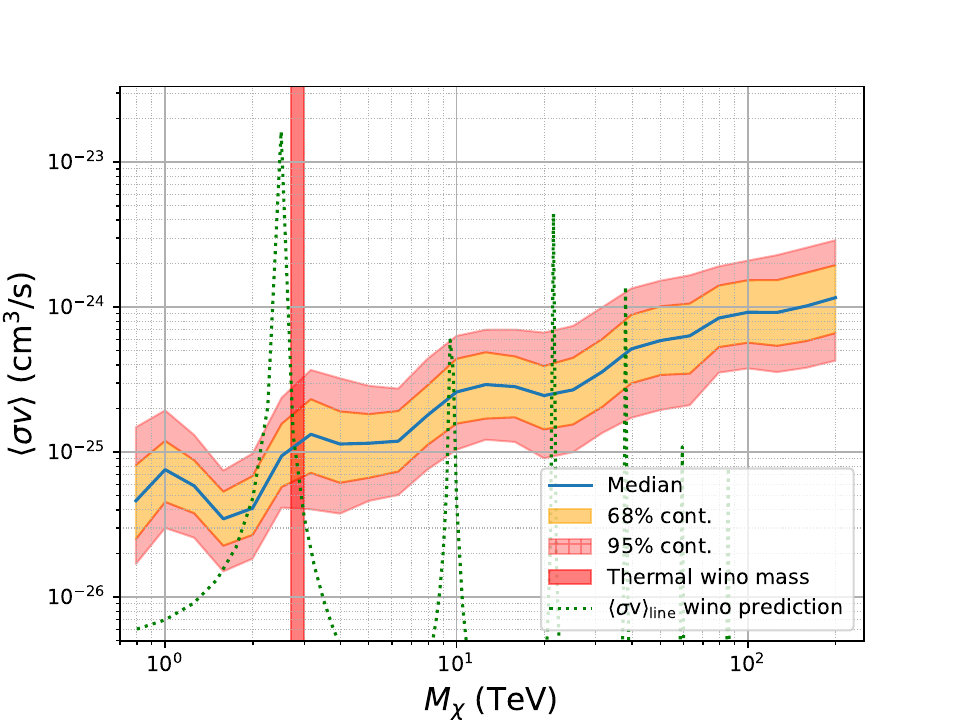}
    \includegraphics[width=0.49\textwidth]{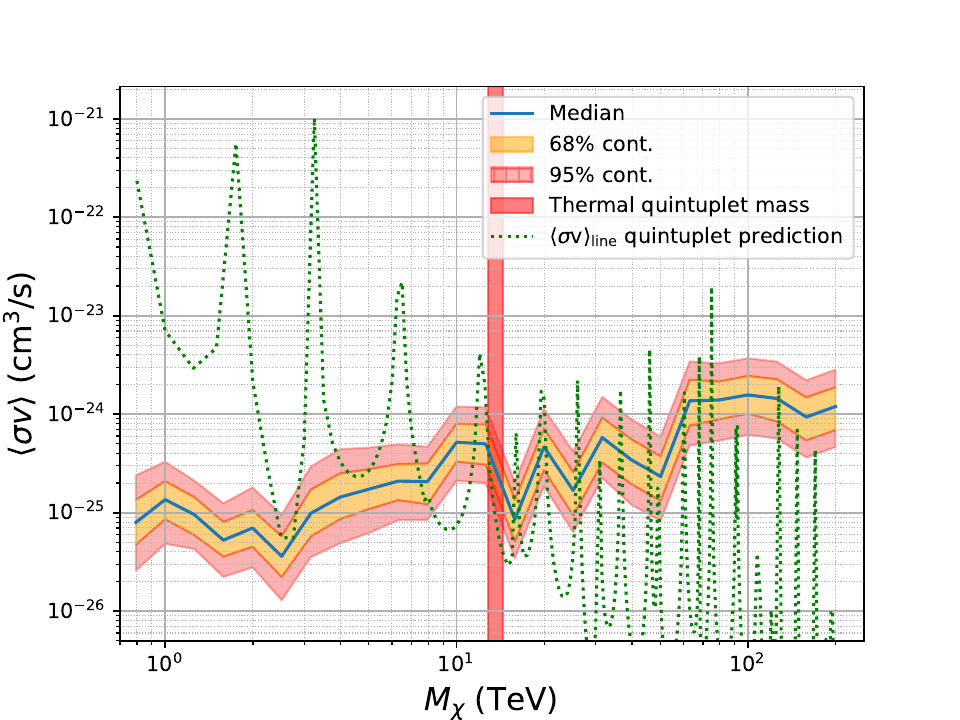}
    \caption{Upper limits (one-sided 95\% confidence level) on the thermally averaged annihilation rates for the wino (left) and quintuplet (right) DM models, including systematic uncertainty bands. The systematic uncertainty here refers to that derived from the $J$-factor. The upper limits are computed using all datasets from observations of 17 dSphs. The solid lines represent the medians of the observed upper limits, while shaded orange and red regions correspond to 68\% and 95\% containment bands, respectively. The red vertical region marks the predicted thermal-relic mass, and the green dotted line denotes the theoretical prediction for the corresponding annihilation rate, the $\langle \sigma v \rangle_\text{line}$ defined in Section \ref{sec:DMSpec}.}
    \label{fig:sys}
\end{figure*}

\begin{figure*}[t!]
    \centering
    \includegraphics[width=0.49\textwidth]{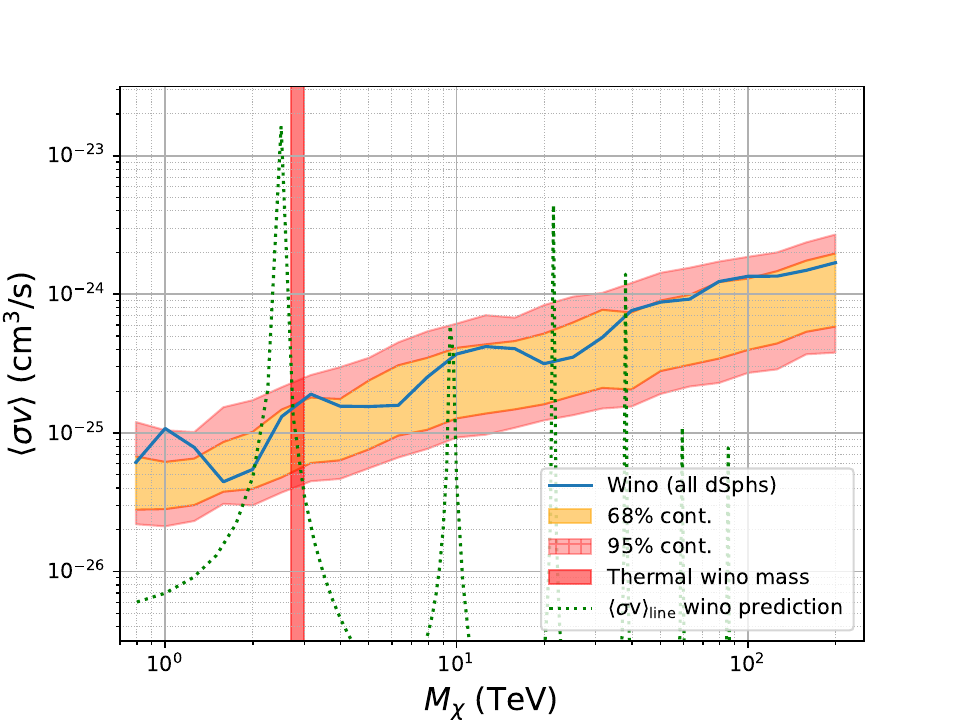}
    \includegraphics[width=0.49\textwidth]{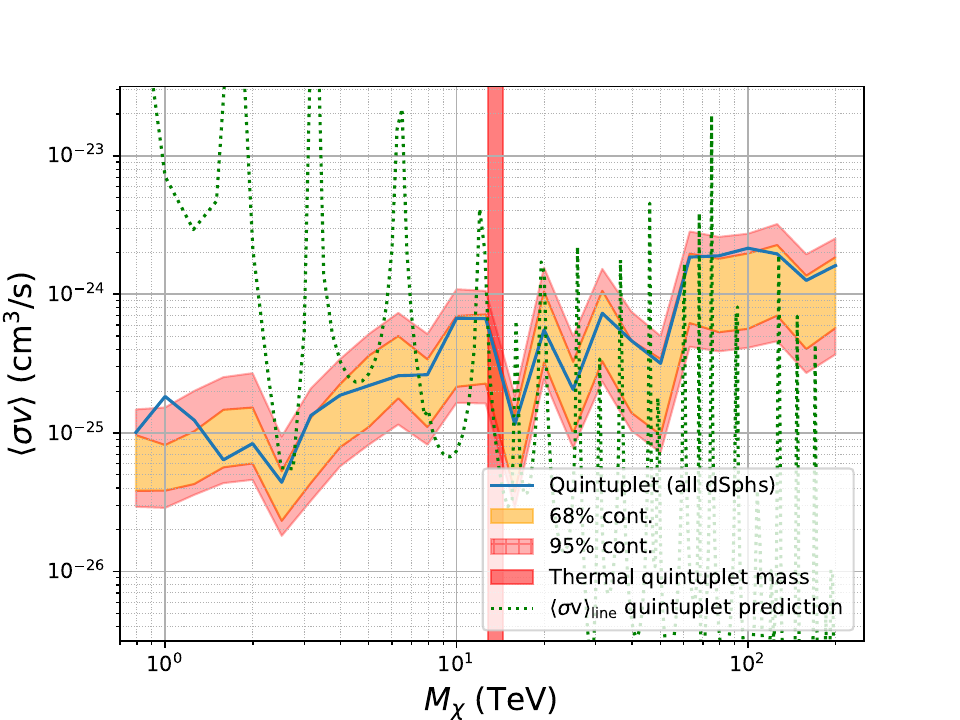}
    \caption{Upper limits (one-sided 95\% confidence level) on the thermally averaged annihilation rates for the wino (left) and quintuplet (right) DM models, compared with the null hypothesis. The null hypothesis band is derived from upper limit estimates which use simulated ON and OFF-regions. These are produced by randomly sampling events from our observed OFF-region data set, thereby capturing the impact of Poisson fluctuations about their observed values. The upper limits are computed using the full dataset from observations of 17 dSphs. Solid lines represent the median upper limits, while the shaded orange and red regions indicate the 68\% and 95\% containment intervals under the null hypothesis, respectively. For this analysis, unlike that of Fig.~\ref{fig:sys}, we fix the $J$-factors. The red vertical region marks the predicted thermal-relic mass, and the green dotted line denotes the theoretical prediction for the corresponding annihilation rate, $\langle \sigma v \rangle_\text{line}$.}
    \label{fig:exp}
\end{figure*}

\subsection{Non-detection with maximum likelihood estimation}
For the wino (triplet) and quintuplet models with masses ranging from 800 GeV to 200 TeV, we search for potential signals from 17 dSphs using the MLE analysis described in Section \ref{subsec:mle}. In both the individual and joint analyses, we find no evidence for DM annihilation signals, with the significance remaining below our threshold value of $\lambda \leq 10$. In other words, the observed spectra are consistent with background fluctuations, in agreement with the previous VERITAS search for a generic DM annihilation signature \citep{VTSDM2024}. 

\subsection{Upper limits on the DM thermally averaged annihilation rate}\label{sec:ul}

As wino and quintuplet DM signals are not identified, we compute one-sided 95\% confidence-level ULs on the thermally averaged annihilation rate for these candidates. Given the significant uncertainties in the $J$-factors, we also estimate the corresponding uncertainty band. To do so, we generate 300 realizations of the $J$-factor for each dSph by randomly sampling the three NFW parameters ($\rho_s$, $r_s$, and $r_t$) from the posterior distributions reported in \cite{Ando2020}. We repeatedly compute the predicted gamma-ray flux as described in Section~\ref{sec:signal}. From these realizations, we extract the median as well as the 68\% and 95\% containment bands for the ULs on the annihilation rate for the two DM models.

In Fig.~\ref{fig:sys}, the blue solid line presents the median ULs over a mass range from 800 GeV to 200 TeV. The shaded bands represent the systematic uncertainties, as 68\% (orange) and 95\% (red) confidence bands, arising from our limited knowledge of the DM distribution in dSphs. The red vertical region indicates the predicted thermal-wino ($M_\chi \simeq$ 2.9 TeV) and quintuplet ($M_\chi \simeq$ 13.6 TeV) masses.  The green dotted line denotes the theoretical prediction for the velocity-averaged annihilation rate, $\langle \sigma v \rangle_{\rm line}$, for wino and quintuplet DM ({\it cf.}~Eq.~\ref{eq:nllalt}). 

\subsection{Comparison with the null hypothesis}

In the absence of a detected wino or quintuplet signal, we assess the significance of the ``observed'' ULs on the thermally averaged annihilation rate by comparing them with the ``expected'' limits under the null hypothesis, which assumes no DM signal. The expected ULs are obtained by computing limits on mock datasets constructed through random sampling of background events (i.e., OFF-region events). The number of mock ON-region events is drawn from a Poisson distribution with the observed number of OFF-region events scaled by the exposure ratio, $\alpha$, such that $N_{\rm on,mock} = \mathrm{Pois}(\alpha N_{\rm off,obs})$. Mock OFF-region counts are generated in a similar manner, incorporating statistical fluctuations. Using these mock datasets, we repeatedly compute ULs to construct an expected limit band for each model. This band reflects the range of statistical fluctuations under the background-only scenario. For this test, we use the same set of $J$-factors to compute both observed and expected ULs, which correspond to the median of the $J$-factor distribution for each dSph.  Since this statistical analysis uses a fixed set of $J$-factors, unlike that of Fig.~\ref{fig:sys}, the upper limit curve does not precisely match that given by the median of the $J$-factor systematic uncertainty band.

Fig.~\ref{fig:exp} shows the observed ULs (blue solid line) with the expected background-only bands for the wino (left) and quintuplet (right) models. The shaded regions represent the 68\% (orange) and 95\% (red) containment bands, respectively. Across the full mass range, the observed constraints are generally consistent with the background expectation at the 95\% confidence level. This confirms that no statistically significant gamma-ray excess is associated with wino or quintuplet signals. The red vertical region and green dot-dashed line correspond to those described in the previous subsection.

\subsection{Contribution from each spectral component}
\begin{figure*}[t!]
    \centering
    \includegraphics[width=0.49\textwidth]{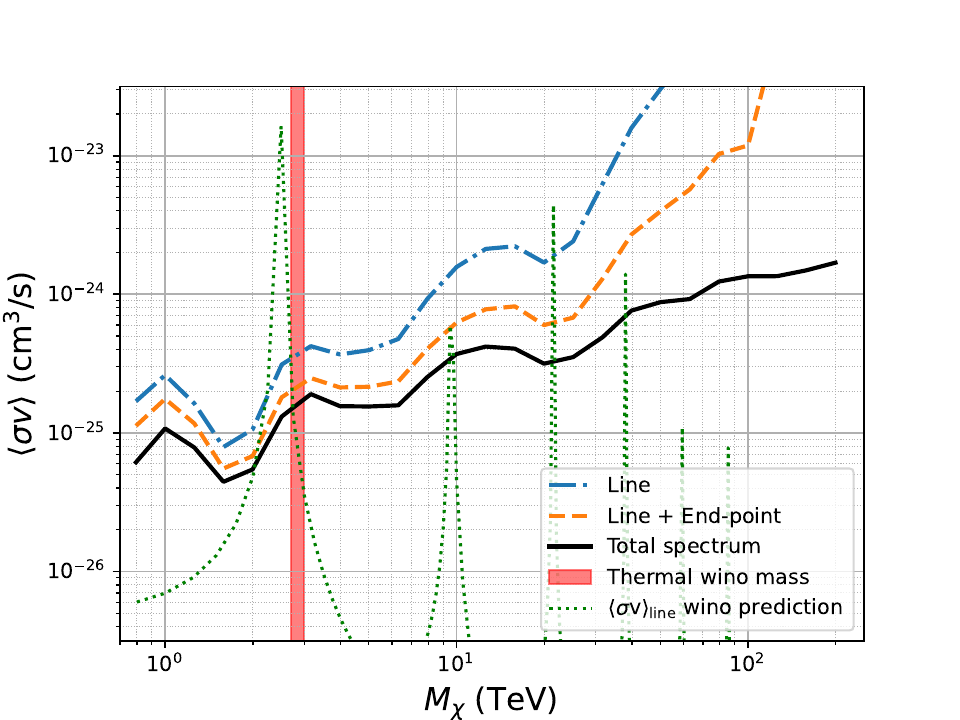}
    \includegraphics[width=0.49\textwidth]{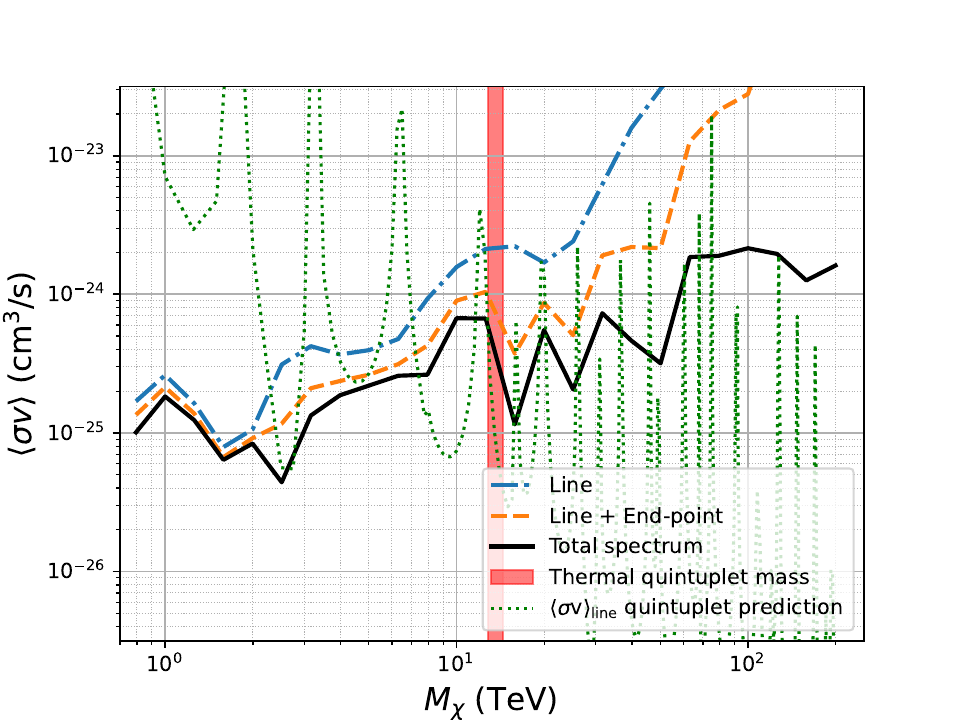}
    \caption{Upper limits (one-sided 95\% confidence level) on the thermally averaged annihilation rate for the wino (left) and quintuplet (right) DM models. For each model, the limits are derived when including only the line component (blue dash-dotted), the line plus end-point component (orange dashed), and the full spectrum including the continuum (black solid). We explain the origin of these different components in Section \ref{sec:DMSpec}. The vertical red shaded bands mark the predicted thermal-relic masses, and the green dotted lines indicate the theoretical predictions for the corresponding annihilation rates, $\langle \sigma v \rangle_\text{line}$.}
    \label{fig:decomp}
\end{figure*}

In order to explore the relative contributions to the upper limits on the annihilation rate, we compute the limits considering different subsets of spectral components: line only, line plus endpoint, and the full spectrum including the continuum (Fig.~\ref{fig:decomp}). The origins of these different components are described in Eq.~\ref{eq:photonSpectrum}.  For both the wino and quintuplet models, the line component dominates at lower masses, while the inclusion of the continuum emission increasingly strengthens the limits at higher masses, where its relative contribution becomes significant. 

Specifically, at the thermal-wino mass, the upper limit computed with the line component only is $3.7\times10^{-25}$ cm$^3$/s, which is lowered by about a factor of two when the end-point component is included. However, adding the continuum component does not significantly change the limit, which becomes $1.6\times10^{-25}$ cm$^3$/s. On the other hand, for the thermal-quintuplet mass, the inclusion of the end-point component leads to about a factor of three improvement over the line-only limit ($2.2\times10^{-24}$cm$^3$/s), and adding the continuum component further lowers the limit to $3.9\times10^{-25}$cm$^3$/s (about a factor of 1.8), highlighting its non-negligible role in this higher-mass regime.

\section{Discussion and Conclusions}\label{sec:discussion}
\begin{figure*}[t!]
    \centering
    \includegraphics[width=0.49\textwidth]{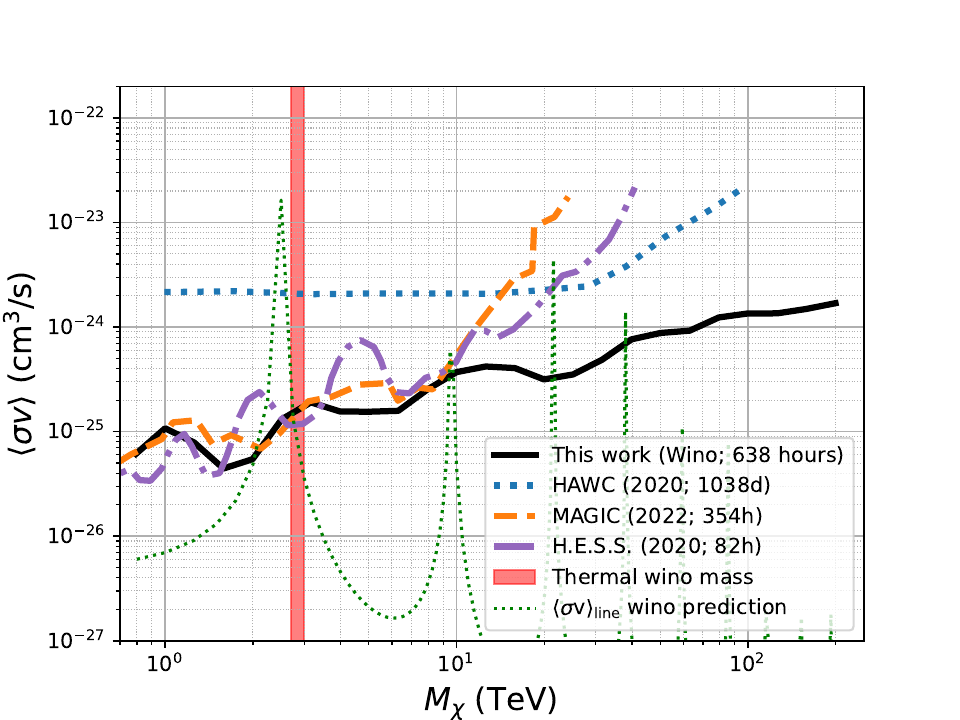}
    \includegraphics[width=0.49\textwidth]{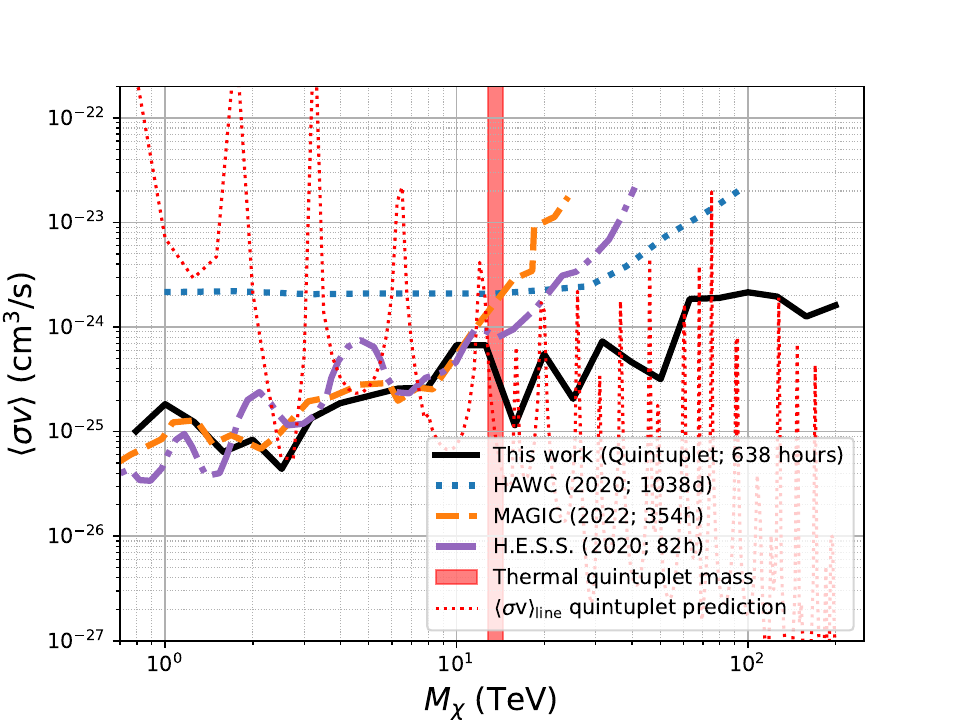}
    \caption{Upper limits (95\% confidence level) on the thermally averaged annihilation rates for the wino (left) and quintuplet (right) dark‐matter candidates are shown, together with other published studies. Our results appear as a solid black curve, while limits for gamma-gamma line searches from MAGIC are plotted as an orange dashed line, those from H.E.S.S. as a purple dash–dotted line, and those from HAWC as a blue dotted line. Note that these limits presented here are derived from dSph observations. The vertical red band indicates the mass range expected for a thermal-relic dark matter, and the green dotted line marks the theoretical prediction for the annihilation rate, $\langle \sigma v \rangle_\text{line}$.}
    \label{fig:result}
\end{figure*}

This work presents 95\% confidence level ULs on the thermally averaged annihilation rate for both the wino and quintuplet models of WIMP dark matter, using 638 hours of VERITAS observation time on 17 dSphs. Both particles remain viable dark matter candidates throughout much of the mass range that we studied. While our results also show that each candidate can be excluded in certain mass ranges, we note that both are still consistent with being thermal relics that constitute all of the dark matter.  
Taking $J$-factors at their central value, the thermal-relic wino (2.9 TeV) escapes exclusion by about a factor of two and the quintuplet (13.6 TeV) by slightly more.  If the estimated $J$-factor in fact lies near its upper 95\% bound, corresponding to the lower edge of the uncertainty band on the annihilation rate UL in Fig.~\ref{fig:sys}, the derived upper limit on the wino annihilation rate approaches the thermal-relic prediction across the allowed range, and much of the thermal-relic region of the quintuplet is excluded, as well. Thus, a combination of near-future improvements, including
a more precise determination of the $J$-factor, could soon give a definitive ruling on the thermal wino and place substantial pressure on the viability of the quintuplet.

Similar to the systematic uncertainty band from $J$-factor variations, the expected UL band (Fig.~\ref{fig:exp}) intersects the theoretically predicted annihilation rate for the wino at its thermal‐relic mass ($\simeq$ 2.9 TeV). This suggests that with a deeper exposure by a next-generation instrument such as the Cherenkov Telescope Array Observatory (CTAO), the thermal wino scenario could be tested or excluded. By contrast, the expected band remains above about half the thermal-predicted range for quintuplet, indicating that even deeper observations are required to definitively rule on that particle as a thermal relic.

Fig.~\ref{fig:result} compares our limits with those reported by other gamma-ray observatories covering a similar energy range: MAGIC \citep{dm_magic2}, HAWC \citep{dm_hawc2}, and H.E.S.S \citep{dm_hess2}. We emphasize that the published results represent upper-limit estimates from line searches, whereas our analysis probes the full wino and quintuplet spectra, and is therefore more sensitive than a line search, assuming common values for the J-factors of the targets.  
We obtained theoretical predictions for these spectra by first calculating the annihilation photon spectra for the  models using a hybrid SCET and non-relativistic effective field theory to obtain the next-to-leading-logarithm resummed differential cross sections, as covered in Sec.~\ref{sec:DMSpec}.  One can thus understand the limits in Fig.~\ref{fig:exp} as bounding the overall normalization factor $\langle \sigma v \rangle_{\text{line}}$ in Eq.~\ref{eq:dflux}. 
Also, the $J$-factors used in this analysis, cited in Table~\ref{tab:j_pars}, are from the more recent study by \cite{Ando2020} (Ando+20) which uses physically motivated priors, whereas the other collaborations' limits shown in Fig.~\ref{fig:result} use $J$-factors from \cite{gs15} or even earlier.  Similarly, the \textit{Fermi}-LAT limit on annihilation to $W^+W^-$ nominally excludes the wino and the quintuplet \citep{Ackermann_2015flat, Safdi_2025sfs}, though \cite{Aghaie_2025iyn} showed a dissenting view on the latter. Again, \textit{Fermi}-LAT relies on older $J$-factor determinations, which yield systematically larger values for our targets of interest. These larger $J$-factors translate into more aggressive limits on the annihilation rate.
When the Ando+20 $J$-factors are qualitatively applied to the other Cherenkov imaging telescopes mentioned above, we expect their results to become weaker due to the upper limit and the $J$-factor being inversely proportional \citep{VTSDM2024}.
This being the case, our work lets us conclude that both the thermal relic wino and quintuplet remain viable candidates for dark matter.  We do, however, rule out these particles in parts of their non-thermal mass range, including most quintuplet masses $<$7.5 TeV.

In future years, we may expect the successor of VERITAS, CTAO, to provide a limit strong enough to rule out or detect the wino and quintuplet models \citep{Rinchiuso:2020skh,cta_line_2024}, along with other real electroweak multiplets \citep{Baumgart_2025ctao}.  
In the case of the wino, several collaborations are close to exclusion. Recent analyses of Galactic Center data already claim to exclude the wino \citep{Rodd:2024qsi,Safdi_2025sfs}, but the nontrivial halo and background modeling inherent to the inner Milky Way make a separate dSph search for this particle vital. A robust exclusion (or discovery!) may therefore be possible with the currently operating instruments, particularly with a combined effort in the near future.

\section*{Acknowledgments}
Our work benefited from discussions with Salvatore Bottaro, Samantha Reisenauer and Nicholas Rodd.  We also want to thank Nicholas Rodd for detailed comments on the manuscript.  This research is supported by grants from the U.S. Department of Energy Office of Science, the U.S. National Science Foundation and the Smithsonian Institution, by NSERC in Canada, and by the Helmholtz Association in Germany. This research used resources provided by the Open Science Grid, which is supported by the National Science Foundation and the U.S. Department of Energy's Office of Science, and resources of the National Energy Research Scientific Computing Center (NERSC), a U.S. Department of Energy Office of Science User Facility operated under Contract No. DE-AC02-05CH11231. We acknowledge the excellent work of the technical support staff at the Fred Lawrence Whipple Observatory and at the collaborating institutions in the construction and operation of the instrument.
MB is supported by the DOE (HEP) Award DE-SC0019470. OC was briefly supported by the Future of Arizona in Research Program. DT is supported by the National Research Foundation of Korea (NRF) grant, RS-2024-00343729 and . EP is supported by an ERC Consolidator Grant (No. 101124914).

\appendix
\section{Theoretical Uncertainty}\label{sec:appendix}
The calculation of the photon spectrum in effective field theory resums many large logarithms. Setting up the effective field theory (EFT) requires specifying an energy scale where the EFT is defined, possibly by matching to a more complete UV theory, or by defining a set of operators and their Wilson coefficients that are determined from experiment.  There is necessarily some ambiguity in the precise choice of this definitional, or ``matching'' scale.  For the simple case of getting effective interactions by integrating out a heavy particle (like the four-fermion processes that describe things like $\mu$ and neutron decay from integrating out the $W$), one may ask whether the matching should occur at exactly the particle mass, or rather at some $\mathcal{O}(1)$ factor times that mass.  In more complicated, multi-scale EFTs, like the SCET and NR-EFT used here for WIMP annihilation, there are other similar scales whose precise definition is ambiguous.  Nonetheless, we know the typical energies of particles that arise from collinear splitting or soft radiation, and these let us make a canonical choice.  

In our theory of interest, the sensitivity to the canoncial scale definition is merely logarithmic, and is further suppressed by the perturbative coupling, $\alpha_W$.  By resumming to NLL, we suppress the logarithmic sensitivity parametrically by another power of $\alpha_W$.  Having defined the natural scales for the different modes in our EFT, we use renormalization group (RG) running to do our log resummation.  This accounts for both real-emission and virtual corrections as particles produced at high-energies in our process give rise to the physical, on-shell $W^\pm,\gamma$ {\it etc.} particles we observe at lower energies.  To obtain a physical result, we must run all operators to a common renormalization scale, $\mu=m_W$.  The renormalization scale $\mu$ is ultimately unphysical, and the fact that our complete annihilation rate is $\mu$-independent is a powerful consistency check on the calculation.  One can find the complete details on the RG running and the anomalous dimensions that determine it in \cite{Baumgart:2017nsr,Baumgart:2018yed}.  The initial scale parameters give the initial conditions in all of the anomalous dimensions used in the RG running scale.  A typical test of theoretical uncertainty is to vary up and down by a factor of two these initial scales relative to some canonical value determined by typical energies in the process being studied.  We detail below how this procedure is augmented to handle the many canonical values that enter into our effective field theory.  It was shown in \cite{Baumgart:2018yed,Baumgart:2023pwn} that the resulting uncertainty bands for the NLL calculation are substantially reduced and fit comfortably inside the corresponding bands in the leading-log (LL) result.  This provides strong evidence that the calculation is under theoretical control.  We demonstrate here that the sensitivity to these quantities is at the percent level, and is thus dwarfed by the astrophysical uncertainties due to the $J$-factor.  

In Sec.~\ref{sec:DMSpec} we outline the full wino and quintuplet differential cross sections.  The wino annihilation cross section is computed at LL and NLL accuracy in \cite{Baumgart:2017nsr,Baumgart:2018yed}, respectively; one can find the quintuplet done to NLL in \cite{Baumgart:2023pwn}.
Hidden in the bottom-line annihilation rates are particular choices for the initial scales that enter into RG running.  Many terms in the calculations are simplified as certain ratios get set 1, causing them to vanish.  The canonical values depend on the sector of the EFT from which they arise, and in our case are:
\begin{align}
\mu_H^0 = 2\,M_{\chi}\,, 
\;\;
\mu_S^0 = 2\,M_{\chi}\sqrt{1-z}\,,
\;\;
\mu_J^0 = 2\,M_{\chi} (1-z)\,,
\nn \\ &\hspace{-6cm}
\mu_{\gamma}^0 = \mW\,, 
\;\;
\nu = 2\,M_{\chi}z\,.
\label{eq:canonical}
\end{align}
%
Appendix A of \cite{Baumgart:2018yed} gives the complete expression for the wino differential cross section at NLL, leaving the initial scales as free parameters.  Plugging in the canonical values from Eq.~\ref{eq:canonical} recovers the central value of the differential annihilation rate.
It can be explicitly noted that their Equation A.14 for the exclusive (line) cross section should be
\begin{align}\label{eq:siglinescale}
\sigma_{\rm exc}^{\rm NLL} = &\,\frac{\pi\, \aW^2\big(\boldsymbol{\mu}\mathbf{_H^0}\big) \sW^2\big(\boldsymbol{\mu}\mathbf{_{\boldsymbol{\gamma}}^0}\big)}{9\, M_{\chi}^2\, v}\, C_H\,U_H \nn \\[3pt]
&\times \bigg\{ \left[ 4 + 4\, r_H^{12/\beta_0} - 8\, r_H^{6/\beta_0}  c_H \right] \big|s_{00}\big|^2
+ \left[ 8 + 2\, r_H^{12/\beta_0} + 8\, r_H^{6/\beta_0}  c_H \right] \big|s_{0\pm}\big|^2 \nn \\
&+ \sqrt{2} \left[ 8 - 4\, r_H^{12/\beta_0} - 4\, r_H^{6/\beta_0}  c_H  \right] \operatorname{Re}\!\Big[s_{00}\, s_{0\pm}^*\Big] 
- 12 \sqrt{2}\, r_H^{6/\beta_0}  s_H \operatorname{Im}\!\Big[s_{00}\, s_{0\pm}^*\Big] \bigg\}\,.
\end{align}
The differences, made apparent with bold text, are noted here since it is not clear in \cite{Baumgart:2018yed} that these should also be varied.
To implement the scale variation into our analysis, we define a ``difference function'' for the annihilation rate in Eq.~\eqref{eq:dsig} to quantify evaluating it at the canonical scales versus twice and half their values.
In practice, we sum in quadrature the differences between the canonical equation and the new equation where each scale parameter is varied up and down by a factor of two.
The slight subtlety for the $\frac{d\langle \sigma v \rangle}{dz}$ difference function is that the $\mu^0_{\gamma}$ and $\nu$ scale parameters must be varied together.
Schematically, the difference function is
\begin{align}\label{eq:difffuction}
\bigg(\frac{d \langle \sigma v \rangle}{dz}\bigg)^{\!\mathrm{dif}} = v \bigg[ \big(C - H\!\uparrow \!\big)^2 \,+ \, \big(C - H\!\downarrow \!\big)^2 \,+ \,\big(C - J\!\uparrow \!\big)^2 \,+ \, \big(C - J\!\downarrow \!\big)^2 \,+ \,
\big(C - S\!\uparrow \!\big)^2 \,+ \, \big(C - S\!\downarrow \!\big)^2
\nn \\
&\hspace{-13cm} + \big(C - \mu\!\uparrow\gamma\!\uparrow \!\big)^2 \,+ \, \big(C - \mu\!\uparrow\gamma\!\downarrow \!\big)^2 \,+ \,
\big(C - \mu\!\downarrow\gamma\!\uparrow \!\big)^2 \,+ \, \big(C - \mu\!\downarrow\gamma\!\downarrow \!\big)^2 \bigg]^{1/2},
\end{align}
where $C$ means that we input the canonical scales given in Eq.~\ref{eq:canonical} into Eq.~\ref{eq:dsig}, and each $X \!\updownarrow$ represents the  function with one of the five scales mentioned above varied either up or down by a factor of 2. 
The difference function for $\sigma_{\mathrm{line}}v$ is much simpler since it only contains the $\mu^0_{H}$ and $\mu^0_{\gamma}$ scale parameters.
We then add the difference function to the canonical annihilation rate, as well as the line cross section to get the maximum shift due to theoretical uncertainty, and subtract to obtain the minimum. We note that this procedure is meant to be conservative as it simultaneously includes the possibilities that scales are too large {\it and} too small, and that all five of them receive a significant shift from their canonical values.  

%
\begin{figure}[H]
\begin{center}
\includegraphics[width=0.8\columnwidth]{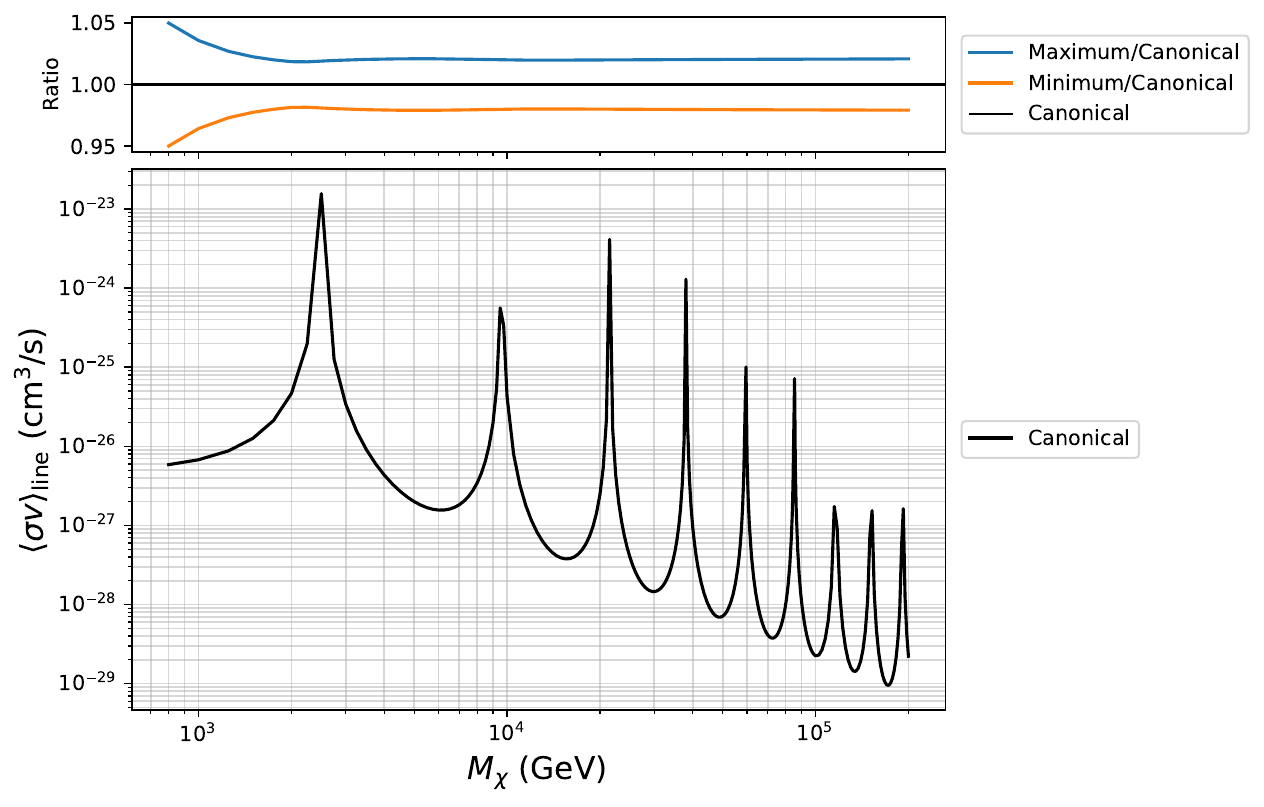}
\end{center}
\vspace{-15pt}
\caption{The line cross section multiplied by velocity for the wino at its canonical (black) scaled values plotted as a function of DM mass, $M_{\chi}$. The subplot above shows the ratios of the line cross section at its maximum (blue) and minimum (orange) values to its canonical one. This is obtained by using a simplified version of Eq.~\ref{eq:difffuction}, that only includes the $\mu^0_H$ and $\mu^0_{\gamma}$ scale parameters.}
\label{fig:linetheoruncplot}
\end{figure}
\begin{figure}[H]
\begin{center}
\includegraphics[width=0.8\columnwidth]{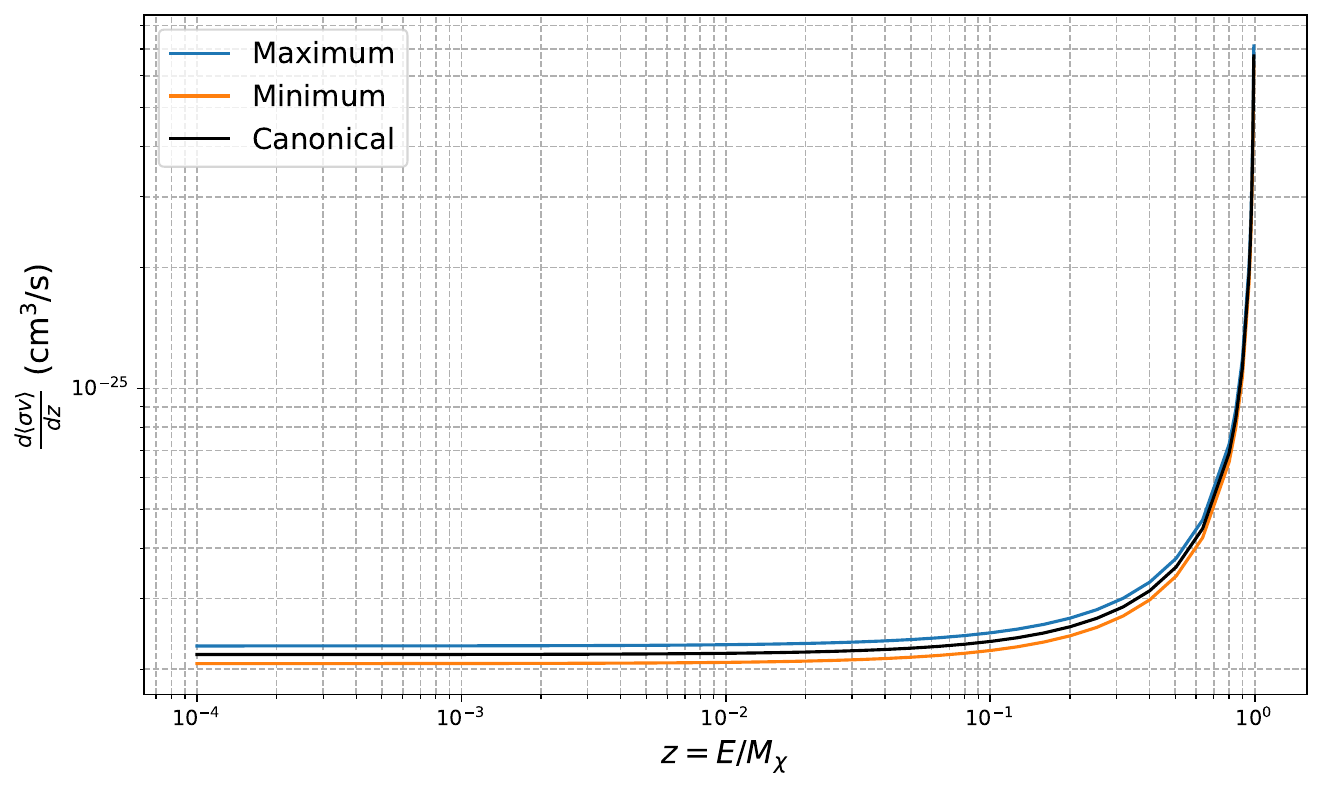}
\end{center}
\vspace{-15pt}
\caption{The annihilation rate as a function of energy fraction $z=\frac{E}{M_{\chi}}$ for the 3 TeV wino at the maximum (blue), canonical (black), and minimum (orange) scaled values. This is obtained using the difference function of Eq.~\ref{eq:difffuction} and the procedure described below it.} 
\label{fig:dsigtheoruncplot}
\end{figure}
\begin{figure}[H]
\begin{center}
\includegraphics[width=0.8\columnwidth]{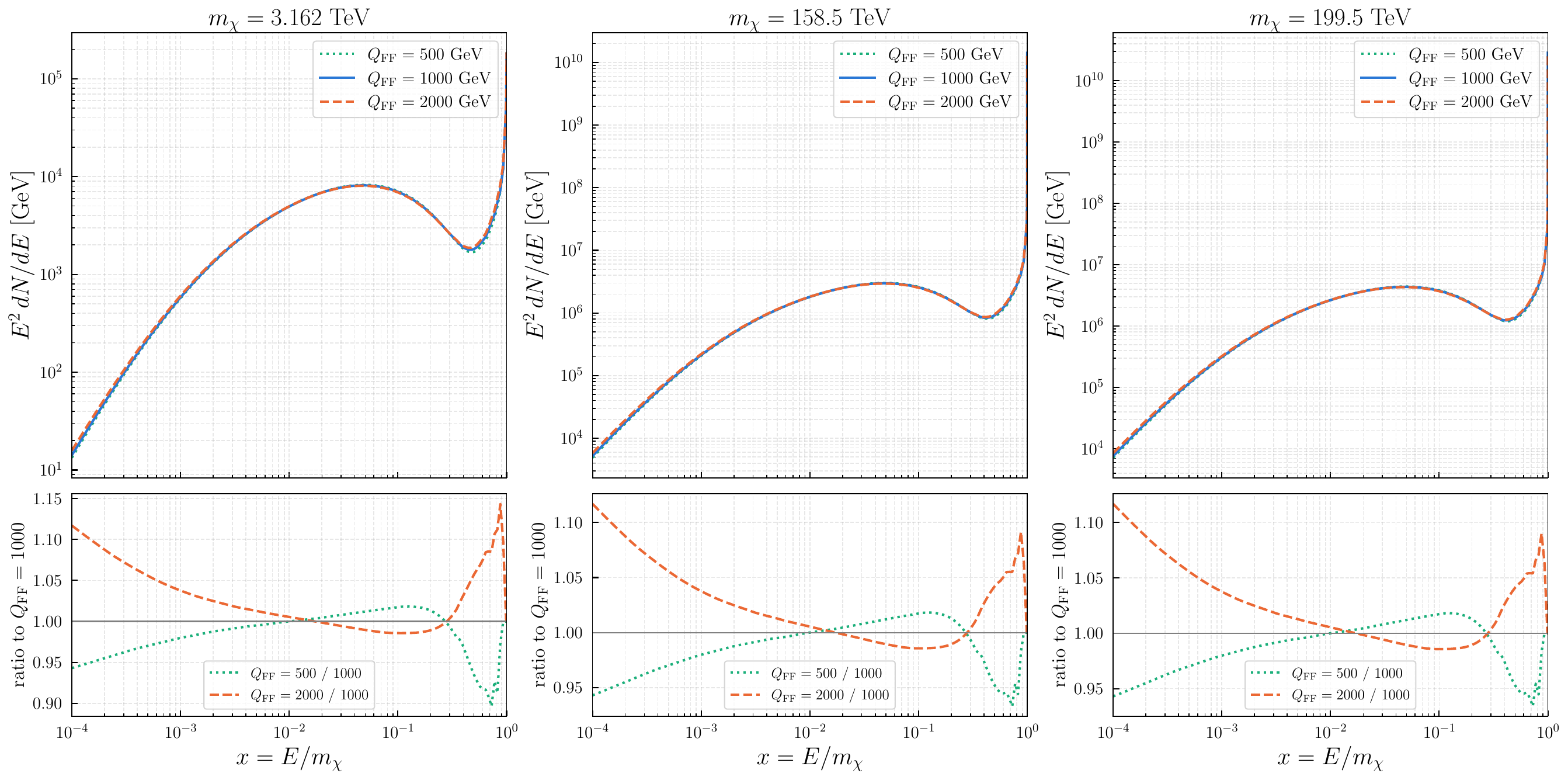}
\end{center}
\vspace{-15pt}
\caption{For the wino, we plot $E^2 dN/dE$ for three different mass values.  For low-values of $x$, we see the sensitivity to the matching scale in LL resummation.  At larger values of $x$, the different matching scales give different amounts of photons from collinear splitting off the $W$.} 
\label{fig:smcunc}
\end{figure}

When we plot Eq.~\eqref{eq:siglinescale} and its maximum and minimum scale variation over our wino mass range in Fig.~\ref{fig:linetheoruncplot}, we see that the varied line cross sections fall essentially within the line width of the canonical value.
We may additionally choose a particular mass to probe this effect in the differential cross section and its analogous scale variations, which is plotted in Fig.~\ref{fig:dsigtheoruncplot}.
We see again that the scale variation has minimal significance to the shape, and only affects the value of the annihilation rate at the few-percent level.
This is particularly the case in our highest photon energy fraction values, which contribute most substantially to the dark matter signal.
Since the theoretical uncertainty from scale variation in the two functions shown above is a few percent or smaller, the propagation of the uncertainty into the full photon spectra of Eq.~\eqref{eq:photonSpectrum} is similarly minute. 
In comparison, the astrophysical uncertainty in the $J$-factors greatly overshadows the theoretical uncertainty explored here ({\it cf.}~Fig.~\ref{fig:sys}).
We thus did not further implement scale variation uncertainty in the analysis. 
We expect an analogously negligible result for the quintuplet since the calculations simply differ from having different Sommerfeld factors.  The EFT-derived functions that are sensitive to scale choice are the same.
There is additional theoretical uncertainty that arises from HDMSpectra, the shower Monte Carlo we use to account for photons arising from $W$ and $Z$ decay \cite{Bauer:2020jay}. Unlike the EFT-derived ``line'' and ``endpoint'' photons, these $W$ and $Z$-initiated ``continuum'' photons are only resummed to LL.  There are additional concerns with HDMSpectra since the fragmentation functions it calculates ({\it cf.}Eq.~\ref{eq:cont}) include both the desired photons from gauge boson decay and those from processes like the collinear splitting $W \rightarrow W\gamma$.  The latter double-count  already included endpoint photons.  Ideally, one would run the EFT to a scale just above $M_{W,Z}$ and then let HDMSpectra handle the decay.  However, HDMSpectra approximates the $W$ and $Z$ as massless and will not accept any high-scale below 500 GeV.  Starting at such a low-scale furthermore misses finite-mass corrections, which can be $\mathcal{O}({\rm few}\;\%)$, and is in a regime where the log-expansion is poor, $\log(500\;{\rm GeV}/m_W) \approx$ 1.6, so fixed-order corrections can be significant.  We thus utilized a higher-matching scale, 1 TeV, where the approximations of HDMSpectra are under better control.  In Fig.~\ref{fig:smcunc}, we can see how the choice of input scale affects our calculated photon flux.  At low $x$, the sensitivity to input scale is just a few percent for those included in the analysis.  We do note that there is a stronger sensitivity at larger values of $x$ coming from the double-counted photons from collinear splitting.  Since one is optimizing the handoff to shower Monte Carlo, an input scale of 2 TeV is less justified.  The additional photon flux we see in it compared to a 1 TeV scale is overwhelmingly doubled-counted photons and we do well to exclude them.  Starting at 1 TeV, may overestimate the photon flux by as much as 10\% for $x$-values between roughly 0.45 and 0.85.  This mild uncertainty concentrated in a couple energy bins is again far subdominant to that from the $J$-factor.  Development of shower Monte Carlo that includes finite $m_{W,Z}$ would allow one to greatly reduce this sensitivity.
Lastly, for the dark matter limit analysis, we used the following numerical inputs for the physical parameters in the calculation.  Standard Model inputs come from the Particle Data Group, mostly \cite{ParticleDataGroup:2024cfk}.  We take $m_W = 80.369$ GeV, $m_Z = 91.1880$ GeV, $\alpha_W(m_Z) = 0.0339$, $\sin^2(\theta_w) = 0.23121$. One beyond-the-Standard Model input we need is the mass splitting between the neutral particle in electroweak multiplet, $\chi^0$, and the singly-charged state, $\chi^\pm$.  For this we use the two-loop result $\Delta M_\chi$ = 164.4 MeV given in \cite{Ibe:2012sx}.

\bibliography{refs}

\end{document}